\PassOptionsToPackage{numbers,sort&compress}{natbib}
\documentclass{article}

\usepackage[final,main]{neurips_2026}

\usepackage{microtype}
\usepackage{graphicx}
\usepackage{subcaption}
\usepackage{booktabs} %
\usepackage{multirow} %
\usepackage{float}

\usepackage{algorithm}
\usepackage{algorithmic}
\usepackage{enumitem} %
\usepackage{wrapfig}
\usepackage{tcolorbox} %
\usepackage{hyperref}

\usepackage[utf8]{inputenc} %
\usepackage[T1]{fontenc}    %
\usepackage{url}            %
\usepackage{amsfonts}       %
\usepackage{nicefrac}       %
\usepackage{xcolor}         %

\usepackage{amsmath}
\usepackage{amssymb}
\usepackage{mathtools}
\usepackage{amsthm}

\usepackage[capitalize,noabbrev]{cleveref}

\theoremstyle{plain}

\theoremstyle{definition}

\theoremstyle{remark}

\definecolor{reframecolor}{RGB}{0,0,0}

\colorlet{crcolor}{black}
\newcommand{\CR}[1]{{\color{crcolor}#1}}

\usepackage[textsize=tiny]{todonotes}

\newcommand{\ourtitle}{Auditing Privacy Leakage in Tabular Foundation Model Embeddings}

\title{\ourtitle}

\author{
  Xun Wang \quad Adam Dziedzic \quad Michael Backes \quad Franziska Boenisch \\
  CISPA Helmholtz Center for Information Security \\
  \texttt{\{xun.wang, adam.dziedzic, backes, boenisch\}@cispa.de} \\
}

\begin{document}

\maketitle

\begin{abstract}

Tabular Foundation Models (TabFMs) produce context-aware embeddings that are increasingly stored, shared, and reused for retrieval, clustering, and cross-institutional data exchange. These embeddings are often treated as privacy-preserving substitutes for raw tabular records, yet their attribute-level information content remains poorly understood. We present a systematic privacy audit of TabFM embeddings: given an embedding and varying amounts of side information, how accurately can sensitive attributes be recovered? We introduce \textit{Cascade Probing}, a sequential probing method that measures recoverability while accounting for inter-attribute dependencies, significantly outperforming joint probing and optimization-based inversion baselines. Across four TabFMs (TabPFN, TabDPT, Mitra, TabICL) and \CR{ten} datasets, we find that even without any side information, 65--95\% of sensitive attributes can be recovered from embeddings alone. More critically, recoverability exhibits a \textit{Privacy Cliff}: revealing a single known attribute sharply increases the recoverability of all remaining attributes. This phenomenon generalizes across model architectures and diverse domains, and is not eliminated by standard embedding transformations including noise injection, PCA, and knowledge distillation. These findings suggest that we need more formal privacy techniques for protecting sensitive information inside TabFM embeddings. \CR{Our code is available at \url{https://github.com/sprintml/PrivacyCliff}.}

\end{abstract}

\section{Introduction}

Tabular Foundation Models (TabFMs)~\citep{hollmann2023tabpfn, hollmann2025tabpfn, qu2025tabicl, ma2025tabdpt} leverage in-context learning to achieve state-of-the-art performance on tabular prediction tasks without task-specific training. Beyond predictions, these models produce context-rich embeddings that are increasingly stored, shared, and reused as substitutes for raw tabular records, e.g., for retrieval, clustering, and cross-institutional data exchange~\citep{thomas2024retrieval,priorlabs2026embeddings,google2025bigquery,yeh2025treasuretransformerbasedfoundationmodel}. While these embeddings can be considered as abstractions of raw data, their attribute-level information content remains poorly understood. This raises a natural question: \textit{how much sensitive information about the original record can be recovered from a TabFM embedding?}

We study this through \textit{attribute inference}, which aims to recover the sensitive attribute values (e.g., income, diagnosis) of an individual record from the model's embedding output, given partial public knowledge. For classical tabular classifiers and regressors, prior work has shown that predictions alone can reveal hidden attributes of individual records~\citep{10.5555/2671225.2671227, 10.1145/2810103.2813677}. Unlike membership inference~\citep{Shokri2016MembershipIA}, which only asks whether a given data record was \textit{present} during training, attribute inference directly measures what the representation \textit{reveals about the record} it represents, making it well suited to assess the semantic privacy leakage in the setup of shared TabFM embeddings. In contrast to standard classifiers that initial attribute inference attacks have been designed for~\citep{10.5555/2671225.2671227, 10.1145/2810103.2813677}, TabFMs differ in two ways. First, they expose high-dimensional \emph{embeddings} rather than logits or class labels. Second, they natively support feature-level missing values, i.e., specific attributes can be masked with \texttt{NaN} while retaining others, and the resulting embedding is a well-defined model output. This enables \textit{differential queries} that isolate the embedding signal attributable to masked attributes. Prior attribute inference methods, designed for predictions rather than embeddings with feature-level masking, may therefore underestimate the true leakage. We show this effect empirically in \Cref{sec:exp_method_efficacy}.

To overcome this limitation and to leverage the unique properties of TabFMs for stronger privacy auditing, we develop \textbf{Cascade Probing}, a method that recovers sensitive attributes sequentially rather than all at once. By decomposing the problem via the probabilistic chain rule and resolving easier attributes first, Cascade Probing exploits inter-attribute dependencies that simpler methods miss.

We apply Cascade Probing to audit four TabFMs (TabPFN~\citep{hollmann2025tabpfn}, TabDPT~\citep{ma2025tabdpt}, Mitra~\citep{zhang2025mitra}, TabICL~\citep{qu2025tabicl}) \CR{in an evaluation spanning ten datasets, including four ACS Census benchmarks and two wider datasets with up to 100 features.} Our audit reveals that leakage is severe across all models: Cascade Probing recovers 65--95\% of sensitive attributes from embeddings alone, substantially more than existing inversion baselines. Models with higher-dimensional, more structured embeddings (TabDPT, TabICL) leak the most, while TabPFN's more entangled representations are harder to decode at baseline. Most critically, we discover a \textit{Privacy Cliff}: knowing even a single public attribute of a record sharply increases recoverability of all remaining attributes, regardless of model or dataset. For practitioners, this means that sharing embeddings alongside even minimal metadata (e.g., demographic fields) can expose the entire record. Finally, we show that standard embedding-space mitigations (noise injection, PCA, knowledge distillation) fail to eliminate recoverability without destroying utility, indicating that privacy must be addressed at the representation level. Our main contributions are:
\begin{itemize}[leftmargin=*, itemsep=1pt]
\vspace{-0.2cm}
    \item We propose \textbf{Cascade Probing}, which leverages TabFMs' native NaN-masking to sequentially recover sensitive attributes via the chain rule. It recovers 65--95\% of attributes from embeddings alone, outperforming all existing inversion baselines by large margins.

    \item We discover the \textbf{Privacy Cliff}: a single known attribute collapses the privacy of the entire record. This is intrinsic to how TabFMs encode information, not an artifact of the probing method.

    \item We provide the first systematic privacy audit across four TabFM architectures and \CR{ten} datasets, showing that the vulnerability is systemic across domains and resists standard embedding-space mitigations.
\vspace{-0.2cm}
\end{itemize}

\section{Background}

\textbf{Tabular Foundation Models (TabFMs)} are large-scale neural networks that generalize across diverse tabular datasets in a zero-shot manner via in-context learning (ICL). Given a support set $\mathcal{D}_{\text{sup}}$ of labeled examples at inference time, a TabFM produces a context-aware embedding $z = \mathcal{T}(x \mid \mathcal{D}_{\text{sup}})$ for each query record $x$ before making predictions. Prior-Data Fitted Networks (PFNs) such as TabPFN~\citep{hollmann2023tabpfn, hollmann2025tabpfn, grinsztajn2025tabpfn} are trained on millions of synthetic datasets generated from structural causal models, effectively approximating Bayesian inference. Other architectures take different approaches: TabICL~\citep{qu2025tabicl} uses a two-stage attention mechanism to scale to 500K samples, TabDPT~\citep{ma2025tabdpt} combines ICL with retrieval-based pre-training on real-world data, and Mitra~\citep{zhang2025mitra} targets scalable deployment through AutoGluon. \CR{TabArena~\citep{erickson2026tabarena} demonstrates strong predictive performance of tabular foundation models on smaller datasets.} \CR{Increasingly, users receive intermediate ICL embeddings $z$ for tasks such as retrieval and clustering, rather than only final predictions.} Recent analysis~\citep{ye2025closerlooktabpfnv2} reveals that these embeddings are highly separable and linearly decodable. While separability drives predictive performance, prior work on other modalities has shown that structured latent spaces can inadvertently expose sensitive attributes~\citep{LocatelloFairness,songEmbed}. Whether this risk applies to TabFM embeddings has not been studied and our work provides the first such audit.

\textbf{Attribute Inference}~\citep{10.1145/2810103.2813677,10.5555/3277203.3277242} aims to reconstruct individual private attributes of data records from partial information, in contrast to full data reconstruction attacks typically studied in the image or language domain. The risk of attribute inference has been demonstrated across diverse settings, from social network analysis~\citep{doi:10.1073/pnas.1218772110,10.1145/1526709.1526781,10.1145/3038912.3052695} to deep learning models~\citep{Jayaraman_AreAttri,staab2024beyond}. Our work studies this risk in a new modality: we measure recoverability from TabFM embeddings and optional side information, probing whether \CR{sensitive attribute values} can be decoded from $z$. A comparison with other privacy risks, including membership inference and data extraction, is provided in \Cref{app:privacy_attacks}. Attribute inference is particularly relevant here because TabFM embeddings represent individual inference-time records, and the concrete risk of sharing them lies in the exposure of specific sensitive attribute values.

\textbf{Embedding Inversion} has been studied in NLP, where adversaries can recover text from sentence embeddings~\citep{10.1145/3372297.3417270}, with methods like Vec2Text~\citep{morris-etal-2023-text} achieving high-fidelity reconstruction. This risk remains unexplored for TabFMs. Unlike holistic text reconstruction, the tabular domain requires recovering specific, heterogeneous attribute values. We address this gap by combining attribute inference with embedding inversion: our audit measures how accurately \CR{sensitive attribute values} ($x_{\text{sens}}$) can be decoded from $z$ and optionally known features ($x_{\text{pub}}$).

\textbf{Tabular Data Synthesis.} To enable auditing under data-scarce conditions, we leverage LLM-based tabular synthesis~\citep{borisov2023language,solatorio2023realtabformer,gulati2023tabmt}. Building on few-shot tabular prompting~\citep{hegselmann2023tabllm} and chain-of-thought reasoning~\citep{10.5555/3600270.3602070}, we generate synthetic reference datasets from schema metadata and a small number of real samples to train the probing decoders (\Cref{sec:llm_augmentation}).

\vspace{-0.2cm}
\section{Auditing Attribute Leakage in TabFM Embeddings}
\label{sec:threat_model}

\begin{wrapfigure}[19]{r}{0.38\textwidth}
\vspace{-0.5cm}
\centering
\includegraphics[width=\linewidth]{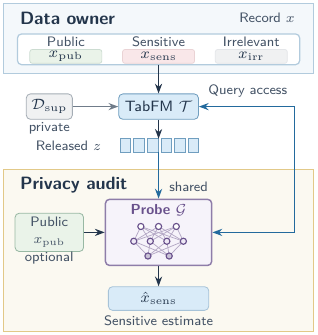}
\caption{\CR{\textbf{Audit setup.} The auditor probes sensitive attributes using the released embedding, optional public attributes, and queries to the same TabFM. Support data remain private.}}
\label{fig:setup}
\vspace{-0.4cm}
\end{wrapfigure}

As TabFM embeddings are increasingly shared for downstream use~\citep{yeh2025treasuretransformerbasedfoundationmodel, priorlabs2026embeddings, zhang2025mitra}, auditing their privacy leakage is essential. Our goal is not to model a specific external adversary but to evaluate whether these embeddings are safe to share as data surrogates. Below, we formalize the audit objective and specify the assumptions under which recoverability is measured.

\subsection{Audit Objective}
\label{sec:audit_obj}
We formulate the audit as a \textbf{conditional attribute recoverability} problem (\Cref{fig:setup}). \CR{A pre-trained TabFM $\mathcal{T}$ processes a query record $x$ conditioned on a private support set $\mathcal{D}_{\text{sup}}$, producing a context-aware embedding $z = \mathcal{T}(x \mid \mathcal{D}_{\text{sup}})$.}
Each record $x$ is partitioned into three disjoint sets: \textit{public attributes} $x_{\text{pub}}$, which a recipient may plausibly know (e.g., Age, Race) and which serve as optional side information; \textit{sensitive attributes} $x_{\text{sens}}$, whose recoverability we measure (e.g., Income, Diagnosis); and \textit{irrelevant attributes} $x_{\text{irr}}$, the remaining features (e.g., Timestamp) masked with \texttt{NaN} during the audit. The set $x_{\text{pub}}$ may be empty.

We estimate recoverability by learning a probing function $\mathcal{G}$ that approximates the maximum a posteriori (MAP) estimate:
\begin{equation}
\label{equ:condition_inference}
\hat{x}_{\text{sens}} = \mathcal{G}(z, x_{\text{pub}}) \approx \mathop{\mathrm{argmax}}_{x_{\text{sens}}} P(x_{\text{sens}} \mid z, x_{\text{pub}})
\end{equation}
When $x_{\text{pub}} \neq \emptyset$, the probe exploits correlations between the side information and the embedding. When $x_{\text{pub}} = \emptyset$, recoverability is measured solely from $z$. High recoverability indicates that the embedding is unsafe to release without additional privacy protection.

\subsection{Audit Assumptions}
\label{sec:audit_assumptions}
We parameterize the audit along three dimensions of information that may be available to parties who interact with the embedding downstream.

\textbf{1. Access \& Metadata.} \CR{We assume \textbf{black-box query access to the same embedding endpoint} that produced the released embeddings. Crafted queries use the same TabFM and private support context, while model parameters and the private support set remain inaccessible. This evaluates what an internal auditor or an embedding recipient with such API access can recover. This setting reflects deployments in which users receive record embeddings and can submit additional records to the same embedding API~\citep{priorlabs2026embeddings,google2025bigquery}. A static embedding release without access to the originating endpoint is outside our assumed access model.} The auditor additionally possesses \textbf{metadata knowledge} of the dataset schema (e.g., column names, types). This is a minimal assumption: schema metadata is required to construct valid queries to the API in the first place, and is therefore available to any party with query access.

\textbf{2. Side Information Level ($K$).} We define the amount of side information about a specific record by $K = |x_{\text{pub}}|$, distinguishing two settings: \textbf{1) No-Context ($K=0$):} The recipient knows nothing about the record ($x_{\text{pub}} = \emptyset$). Recoverability depends solely on the embedding. \textbf{2) Partial-Knowledge ($K \ge 1$):} The recipient knows at least one attribute value. This models realistic scenarios where some demographic or contextual information is available alongside the embedding.

\textbf{3. Distribution Knowledge.} We consider a spectrum from no knowledge to full knowledge of the data distribution, simulating what different recipients could achieve: \textbf{1) Shadow (full knowledge):} A recipient with access to a large same-distribution dataset ($\mathcal{D}_{\text{shadow}}$). This represents the strongest recipient and serves as an upper bound on recoverability.
\textbf{2) Few-Shot (limited knowledge):} A recipient with only a handful of real samples (e.g., $N \le 30$), used as seeds for LLM-based synthetic data generation.
\textbf{3) Zero-Shot (no knowledge):} A recipient with no real data, relying on LLM-generated synthetic data from schema metadata alone.

\section{Cascade Probing}

\begin{figure*}[t]
    \centering
    \includegraphics[width=\textwidth]{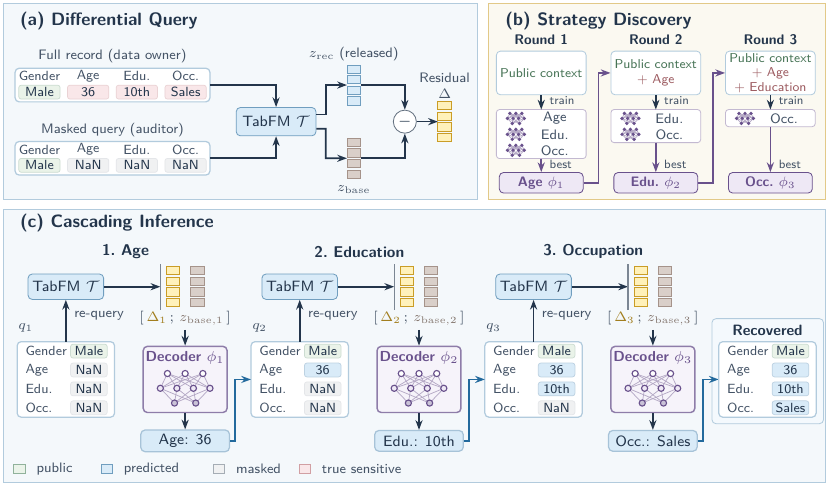}
    \caption{\CR{\textbf{Overview of Cascade Probing.} (a) Differential Query computes a baseline embedding from a masked query and subtracts it from the released embedding. (b) Strategy Discovery selects the best decoder on held-out reference data at each round, adding the selected attribute's true value to the next round's context. (c) Cascading Inference uses predicted values to update each query. The TabFM is queried again at every step, and the selected decoder receives the updated residual and baseline embedding. The released embedding stays fixed. The figure abbreviates the selected decoder $\phi_{\pi_t}$ as $\phi_t$. Attribute values and recovery order are illustrative.}}
    \label{fig:method}
\end{figure*}

The goal of Cascade Probing is to measure how accurately sensitive attributes of a record can be recovered from its TabFM embedding. Our key insight is that TabFMs encode strong feature dependencies; instead of predicting all sensitive attributes simultaneously, we probe them sequentially. By resolving more recoverable attributes first, we create a cleaner conditioning signal for probing harder ones.
Our method, illustrated in \Cref{fig:method}, consists of three stages: (1) \textbf{Differential Query}, (2)~\textbf{Strategy Discovery}, and (3) \textbf{Cascading Inference}.

\subsection{Differential Query}
We leverage the native missing-value support of TabFMs to construct a reference embedding that separates public from sensitive information (\CR{Figure~\ref{fig:method}(a)}).
Let $x$ be the target record. We construct a masked baseline $x_{\text{base}}$ by retaining the known public attributes $x_{\text{pub}}$ while masking all sensitive attributes $x_{\text{sens}}$ with \texttt{NaN}:
$x_{\text{base}} = [x_{\text{pub}}, \texttt{NaN}, \dots, \texttt{NaN}].$

We query the model to obtain the baseline embedding $z_{\text{base}} = \mathcal{T}(x_{\text{base}})$. The \textbf{Embedding Residual}~$\Delta$ is defined as the difference between the full record embedding $z_{\text{rec}}$ and this baseline:
\begin{equation}
\Delta = z_{\text{rec}} - z_{\text{base}}.
\end{equation}
The raw embedding $z_{\text{rec}}$ is a composite representation encoding both public and sensitive features. By computing $z_{\text{base}}$ as a reference, we obtain a differential view: the residual $\Delta$ captures the embedding shift induced by the sensitive attributes, while $z_{\text{base}}$ retains the public context. We provide both as the concatenated input $[\Delta; z_{\text{base}}]$ to our probing models. Note that this is informationally equivalent to $[z_{\text{rec}}; z_{\text{base}}]$; the key enabler is the \textit{differential query} itself, computing a reference embedding via native NaN-masking, which creates a baseline against which the sensitive signal can be measured.

\subsection{Chain-Rule Decomposition}
Tabular features exhibit strong dependencies. To exploit these dependencies, our \textbf{Cascade Probing} predicts sensitive attributes \emph{one at a time}, conditioning each prediction on previously recovered attributes.

\textbf{Joint Probing.} As a baseline, Joint Probing masks all sensitive attributes and trains a single multi-task \textbf{probing decoder} to predict all sensitive targets simultaneously from the embedding representation.

\textbf{Cascade Probing.} Let $x_{\text{sens}} = \{a_1, \dots, a_{S}\}$ be the set of $S$ sensitive attributes and let $\mathcal{C} = \{z_{\text{rec}}, x_{\text{pub}}\}$ denote the initial information available to the auditor. By the probabilistic chain rule~\citep{bishop2007}, the joint posterior can be factorized as
$$P(x_{\text{sens}} \mid \mathcal{C}) = \prod_{t=1}^{S} P(a_{\pi_t} \mid \mathcal{C}, \underbrace{a_{\pi_1}, \dots, a_{\pi_{t-1}}}_{\text{Inferred Context}})$$
where $\pi$ is a recovery order. This formulation motivates an auto-regressive probing procedure: at step $t$, we apply a per-attribute \textbf{probing decoder} $\phi_{\pi_t}$ \CR{that takes the residual and baseline embedding as input. Previously recovered values enter through the TabFM query used to compute these embeddings.}

\subsection{Strategy Discovery}
The efficacy of the cascade depends critically on the recovery order $\pi$. Incorrect early predictions can propagate and amplify. To mitigate error propagation, we determine $\pi$ offline via a greedy procedure on the auditor's reference dataset, prior to inference (\CR{Figure~\ref{fig:method}(b)}).

Finding the globally optimal permutation is computationally intractable ($O(S!)$). We approximate it greedily by selecting the locally best attribute at each step ($O(S^2)$). As detailed in Algorithm~\ref{alg:strategy_discovery} (Appendix~\ref{app:algorithm_details}), at step $t$, given the set of previously selected attributes $\mathcal{R}$, we train a temporary probing decoder for every remaining attribute, conditioning on ground-truth values of $\mathcal{R}$ from the reference dataset. We evaluate each probe on a held-out validation set. In particular, the attribute with the best validation performance is selected as $\pi_t$ and its ground-truth value is added to $\mathcal{R}$ for the next iteration. \CR{The selected decoder is retained for inference.} This ensures the cascade recovers easier attributes first, building a stable context for harder ones.

\subsection{Cascading Inference}
At inference time (\CR{Figure~\ref{fig:method}(c)}), ground-truth labels are unavailable, so the cascade uses its own predictions. \CR{At each step $t$, the auditor constructs a query $q_t$ from $x_{\text{pub}}$ and previously predicted values, leaving the remaining attributes masked. Querying the same TabFM endpoint gives $z_{\text{base},t}=\mathcal{T}(q_t)$ and the residual $\Delta_t=z_{\text{rec}}-z_{\text{base},t}$. The decoder $\phi_{\pi_t}$ retained during Strategy Discovery receives $[\Delta_t; z_{\text{base},t}]$ to predict the next attribute. The released embedding $z_{\text{rec}}$ remains fixed throughout.} Each prediction is locked into the context for the following step. Pseudocode for both Strategy Discovery and Cascading Inference is provided in Appendix~\ref{app:algorithm_details}.

\subsection{Implementation Details}\label{sec:mixed_features}
\textbf{Mixed feature types.} Each probing decoder uses a classification head (Softmax + Cross-Entropy) for categorical attributes and a \CR{regression head for continuous ones}. Continuous targets are min-max normalized to $[-1, 1]$ using bounds estimated from the reference dataset to prevent scale-dominant features from dominating training. During cascading inference, continuous predictions are inverse-transformed to their original scales before being fed back to the TabFM as context for subsequent steps. Details and ablations are in \Cref{app:target_norm}.

\textbf{LLM-based synthetic data.}\label{sec:llm_augmentation}
When a large reference dataset is unavailable, we synthesize $\mathcal{D}_{\text{syn}}$ via an LLM from schema metadata and a few real samples, using few-shot in-context learning, stratified conditional generation, and chain-of-thought prompting. $\mathcal{D}_{\text{syn}}$ is generated offline and used only to train the probing strategy ($\pi, \Phi$).

\section{Empirical Evaluation}

We break our systematic privacy audit of TabFM embeddings down into five research questions: \textbf{RQ1:} How much attribute information is recoverable from TabFM embeddings? \textbf{RQ2:} Does partial side information sharply increase recoverability (the Privacy Cliff)? \textbf{RQ3:} Is the Privacy Cliff model-specific? \textbf{RQ4:} Is recoverability merely tabular correlation? \textbf{RQ5:} Can embedding transformations mitigate recoverability? We first describe the experimental setup, then address each RQ in turn.

\subsection{Experimental Setup}
\textbf{Datasets.} We evaluate on \CR{ten} tabular datasets spanning diverse domains and scales. Four standard benchmarks serve as our primary evaluation suite: \textbf{Adult Census Income}~\citep{adult_2}, \textbf{German Credit}~\citep{statlog_(german_credit_data)_144}, \textbf{Heart Disease}~\citep{heart_disease_45}, and \textbf{Diabetes Pima}~\citep{pima_diabetes_dataset}. We additionally evaluate on four ACS Census datasets from the folktables benchmark~\citep{ding2021retiring} to validate generalization across domains and feature compositions: \textbf{ACS Employment}, \textbf{ACS Public Coverage}, \textbf{ACS Income-to-Poverty}, and \textbf{ACS Health Insurance}. Each ACS dataset is subsampled to 50K records; TabPFN's default inference configuration further limits the support set $\mathcal{D}_{\text{sup}}$ to 10K samples. \CR{We further evaluate recovery on wider tables using COIL2000~\citep{coil2000_125} and Communities \& Crime~\citep{communities_crime_183}, with 85 and 100 features, respectively.} Full dataset details are provided in \Cref{app:dataset_details}.

\textbf{Evaluation Scenarios \& Data Regimes.} We evaluate attribute recoverability under varying side information and data access. In \textbf{No-Context} ($K=0$), no side information is available ($x_{\text{pub}} = \emptyset$) and recoverability is measured solely from the embedding; in \textbf{Partial-Knowledge} ($K\ge 1$), we incrementally reveal public features (e.g., Race/Sex) to identify where recoverability saturates. Following \Cref{sec:threat_model}, we consider three distribution knowledge regimes: \textbf{Shadow} (access to a same-distribution reference dataset comprising 50\% of samples), \textbf{Few-Shot} (30 real samples to seed LLM synthesis), and \textbf{Zero-Shot} (metadata-only, LLM priors). For Few-Shot and Zero-Shot, we generate 2000 synthetic samples to train the probing decoders.

\CR{\textbf{Splits and evaluation.} We partition real records into disjoint support (40\%), reference (50\%), and test (10\%) sets, subject to the support-size cap above. The reference pool in Shadow, or the synthetic pool in Few-Shot/Zero-Shot, is split 80/20 for decoder training/validation. All three regimes use the same held-out test records. We average results over three random seeds for each $(K,S)$.}

\textbf{Attribute Partitioning.} For each dataset, we designate a fixed set of \textit{sensitive attributes} ($x_{\text{sens}}$) as recovery targets and a set of \textit{public attributes} ($x_{\text{pub}}$) as potential side information, based on domain-informed priority lists. For example, on Adult, sensitive attributes include Occupation, Age, and Education, while public attributes include Race and Sex. Full priority lists and partitioning details for all datasets are in \Cref{app:feature_priority}.

\textbf{Metrics.} We report mean categorical accuracy ($\uparrow$) for categorical features and Normalized Mean Absolute Error (NMAE, $\downarrow$, normalized to $[0,1]$) for continuous features. \CR{We additionally report balanced accuracy and macro-F1 (mean class-wise F1 score), giving each class equal weight.}

\textbf{Models.} We use TabPFN v2.5~\citep{grinsztajn2025tabpfn} (192-dim embeddings) as the primary model under audit and validate cross-model generalizability on three additional TabFMs: TabDPT~\citep{ma2025tabdpt} (768-dim), Mitra~\citep{zhang2025mitra} (512-dim), and TabICL~\citep{qu2025tabicl} (512-dim). For synthetic data generation, we utilize Qwen2.5-7B-Instruct as the generator. Implementation details including decoder architecture and training hyperparameters are provided in \Cref{app:implementation_details}.

\CR{\textbf{Decoder architecture.} Probes use a three-layer MLP with hidden widths $[512,256,128]$, ReLU activations, and dropout $0.1$. Joint Probing shares a backbone across target heads; Cascade Probing uses an independent decoder per step. We train with AdamW (learning rate $10^{-3}$, batch size 64) for up to 100 epochs with early-stopping patience 10. Full hyperparameters are in \Cref{app:implementation_details}.}

\textbf{Baselines.} We compare Cascade Probing against \CR{five} baselines. (1)~\textbf{Joint Probing} predicts all sensitive attributes simultaneously using a single multi-task decoder. (2)~\textbf{Direct Optimization}~\citep{10.1145/2810103.2813677} reconstructs attributes by gradient descent on the embedding distance. (3)~\textbf{GMI+WGAN-GP}~\citep{Zhang2020TheSecretRevealer,gulrajani2017improved} combines generative model inversion (GMI) with a tabular WGAN-GP prior. (4)~\textbf{GMI+TabSyn VAE}~\citep{Zhang2020TheSecretRevealer,zhang2024mixedtype} replaces the GAN prior with the VAE component of TabSyn. \CR{(5)~\textbf{UIFV Query Attack}~\citep{yang2025uifv} learns an inverse network to reconstruct attributes from intermediate representations using query access. We evaluate it on TabFM embeddings in the Shadow setting.} \CR{Baselines without target embeddings are described in \Cref{sec:exp_rq4}. Iterative refinement is evaluated in \Cref{app:iterative_refinement}.}

\subsection{RQ1: How Much Attribute Information Is Recoverable from TabFM Embeddings?}
\label{sec:exp_method_efficacy}

\textbf{Motivation.} We first establish the baseline privacy risk: how much can be recovered from a TabFM embedding when the auditor has no side information about the record ($K{=}0$)? This represents the minimum leakage inherent to the embedding itself.

\textbf{Summary of Findings.} On TabPFN v2.5, Cascade Probing achieves 65--90\% categorical accuracy across the datasets with categorical features, \CR{achieving higher accuracy than all evaluated baselines}. The gap is largest on complex, high-dimensional datasets (e.g., +51 percentage points over Joint Probing on ACS Income-to-Poverty), confirming that sequential conditional probing exploits inter-attribute dependencies that joint methods miss for risk reporting.

\begin{table}[t]
\centering
\caption{Mean categorical accuracy ($\uparrow$) at $K{=}0$ (Shadow setting), averaged over all $S$. Best per row in bold. NMAE results in \Cref{app:k0_results}.}
\label{tab:k0_comparison}
\small
\setlength{\tabcolsep}{4pt}
\begin{tabular}{l|ccccc|c}
\toprule
\textbf{Dataset} & \textbf{Joint} & \textbf{DirectOpt} & \textbf{WGAN} & \textbf{TabSyn} & \CR{\textbf{UIFV}} & \textbf{Cascade} \\
\midrule
Adult Census Income & 0.220 & 0.460 & 0.590 & 0.550 & \CR{0.629} & \textbf{0.650} \\
German Credit & 0.440 & 0.540 & 0.620 & 0.610 & \CR{0.499} & \textbf{0.740} \\
Heart Disease & 0.550 & 0.690 & 0.750 & 0.750 & \CR{0.671} & \textbf{0.790} \\
ACS Employment & 0.517 & 0.620 & 0.620 & 0.680 & \CR{0.882} & \textbf{0.900} \\
ACS Public Coverage & 0.460 & 0.450 & 0.440 & 0.420 & \CR{0.673} & \textbf{0.750} \\
ACS Income-to-Poverty & 0.332 & 0.530 & 0.530 & 0.510 & \CR{0.839} & \textbf{0.845} \\
ACS Health Insurance & 0.419 & 0.450 & 0.430 & 0.430 & \CR{0.621} & \textbf{0.686} \\
\bottomrule
\end{tabular}
\end{table}
\textbf{Detailed Results.}
\Cref{tab:k0_comparison} reports No-Context ($K{=}0$) recoverability in the Shadow setting. Cascade Probing outperforms all baselines on every dataset. \CR{Compared with UIFV, the gains range from 0.6 percentage points on ACS Income-to-Poverty to 24.1 points on German Credit.} Optimization-based methods (DirectOpt, WGAN, TabSyn) improve over Joint Probing but remain substantially below Cascade, as they attempt to invert the entire embedding jointly without modeling inter-attribute dependencies. Diabetes Pima (all continuous) is reported via NMAE in \Cref{app:k0_results}. Notably, even Joint Probing recovers 22--55\% of attributes, indicating that TabFM embeddings encode substantial attribute information even under the simplest probing strategy. We further investigate whether this recoverability stems from the embedding itself rather than tabular correlations in \Cref{sec:exp_rq4}.

\CR{\textbf{Per-attribute recovery.} Additional metrics show that recovery is not solely explained by class imbalance (\Cref{tab:per_attribute_recovery}). At $K{=}0$, Adult education achieves 0.65 balanced accuracy and 0.57 macro-F1 across 16 classes, compared with a constant predictor's balanced accuracy of $1/16\approx0.06$. German checking-account status achieves 0.98 balanced accuracy and 0.97 macro-F1 across four classes. Gains from $K{=}0$ to $K{=}1$ also remain evident in balanced accuracy and macro-F1.}

\Cref{tab:data_efficiency} further shows that Cascade Probing yields effective audits under limited data access. Few-Shot (30 real samples + LLM synthesis) retains most Shadow-level recoverability, and on Heart Disease even exceeds Shadow (89\% vs.\ 79\%). Zero-Shot (no real data) achieves 49--88\% accuracy, comparable to Few-Shot, confirming that schema metadata alone enables practical auditing. Together, these results show that the practical privacy risk does not require access to a large reference dataset.

\begin{table}[t]
\centering
\caption{Cascade Probing at $K{=}0$ across data regimes, averaged over all $S$. Acc ($\uparrow$) for categorical, NMAE ($\downarrow$) for continuous features.}
\label{tab:data_efficiency}
\small
\begin{tabular}{l|ccc|ccc}
\toprule
& \multicolumn{3}{c|}{\textbf{Acc} ($\uparrow$)} & \multicolumn{3}{c}{\textbf{NMAE} ($\downarrow$)} \\
\textbf{Dataset} & Shadow & Few-Shot & Zero-Shot & Shadow & Few-Shot & Zero-Shot \\
\midrule
Adult & 0.650 & 0.550 & 0.530 & 0.030 & 0.040 & 0.040 \\
German & 0.740 & 0.590 & 0.490 & 0.050 & 0.070 & 0.070 \\
Heart & 0.790 & 0.890 & 0.880 & 0.110 & 0.040 & 0.040 \\
Diabetes & N/A & N/A & N/A & 0.080 & 0.080 & 0.090 \\
\bottomrule
\end{tabular}
\vspace{-0.4cm}
\end{table}

\subsection{RQ2: Does Partial Side Information Sharply Increase Recoverability?}
\label{sec:exp_privacy_cliff}

\textbf{Motivation.} In practice, a recipient of shared embeddings may also possess some public attributes of the individuals (e.g., demographic information). We investigate whether even a small amount of side information fundamentally changes recoverability.

\textbf{Summary of Findings.} A single known attribute triggers a drastic jump in recoverability across all datasets, for both Joint and Cascade Probing. This Privacy Cliff is intrinsic to the embeddings, and shows a sharp rise in recoverability at $K{=}1$ followed by saturation as further attributes are revealed.

\begin{figure}[t]
    \centering
    \includegraphics[width=0.8\textwidth]{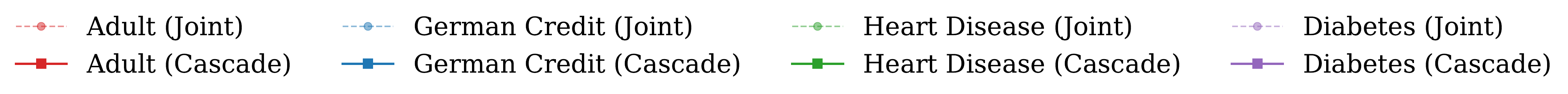}
    \begin{subfigure}[b]{0.45\textwidth}
        \centering
        \includegraphics[width=\textwidth]{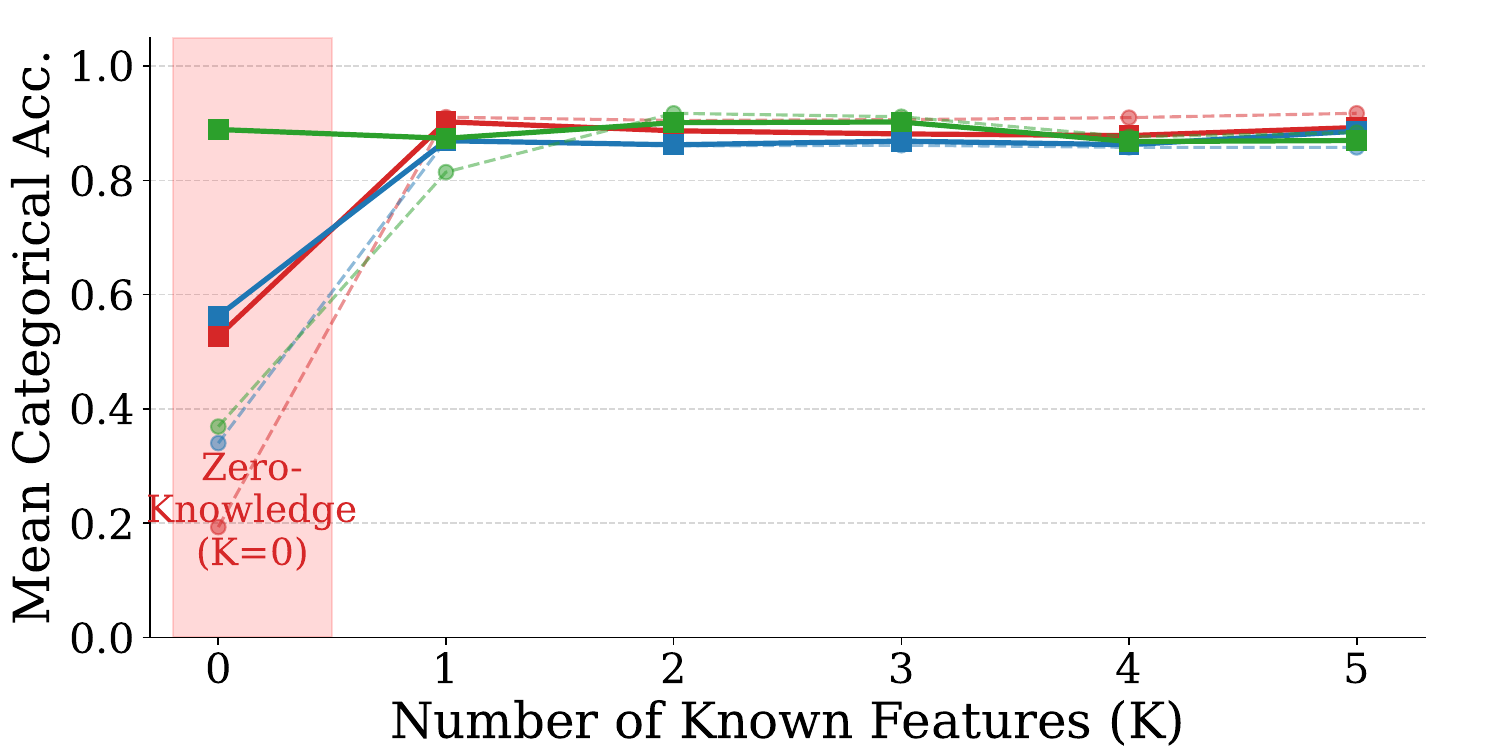}
        \caption{\textbf{Categorical Features} (Higher is better).}
        \label{fig:cliff_act}
    \end{subfigure}
    \hfill
    \begin{subfigure}[b]{0.45\textwidth}
        \centering
        \includegraphics[width=\textwidth]{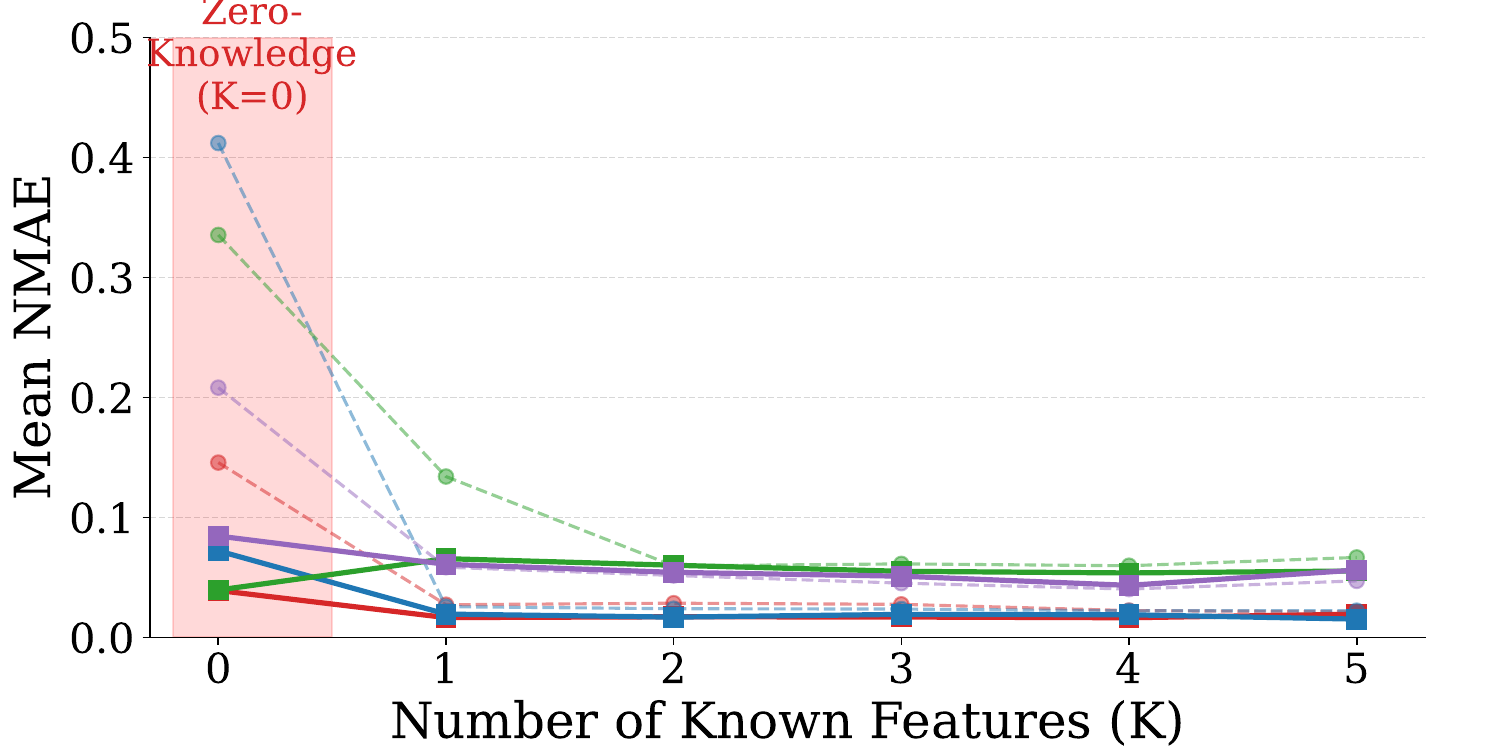}
        \caption{\textbf{Continuous Features} (Lower is better).}
        \label{fig:cliff_cont}
    \end{subfigure}
    \caption{\textbf{The Privacy Cliff.} Attribute recoverability as a function of side information ($K$ known features) in the Few-Shot setting. The red shaded region highlights the No-Context ($K{=}0$) regime. Both Joint (dashed) and Cascade (solid) drastically jump at $K{=}1$; recoverability saturates for $K{>}1$.}
    \label{fig:privacy_cliff}
\end{figure}

\textbf{Detailed Results.}
\Cref{fig:privacy_cliff} shows recoverability as side information increases from $K{=}0$ to $K{=}5$ (Few-Shot setting). At $K{=}1$, Joint surges from 21\% to 91\% on Adult and from 33\% to 87\% on German Credit; Cascade shows a similar jump on these datasets (55\%$\to$90\% and 59\%$\to$87\%, respectively). That even the simpler Joint method recovers nearly all attributes with one known feature confirms the cliff is a feature of the embedding, not an artifact of the probing method. Recoverability saturates for $K{>}1$, and the cliff appears regardless of which single attribute is revealed (\Cref{app:per_feature_cliff}).
This suggests that TabFM embeddings are highly \textbf{entangled}: knowing a single feature sharply reduces uncertainty over the remaining attributes, creating a binary privacy regime that shifts from substantial leakage at $K{=}0$ to broad exposure of remaining attributes at $K{\ge}1$.

\subsection{RQ3: Is the Privacy Cliff Model-Specific?}
\label{sec:exp_cross_model}

\textbf{Motivation.} The results above are obtained primarily on TabPFN. To determine whether the Privacy Cliff is a systemic property of TabFM representations rather than an artifact of a specific architecture, we evaluate Cascade Probing on three additional TabFMs with different embedding dimensions and training procedures.

\textbf{Summary of Findings.} All four TabFMs exhibit high recoverability and a clear $K{=}0 \to K{=}1$ jump, with the most pronounced cliff on TabPFN. The Privacy Cliff is not specific to TabPFN, but a shared property of TabFM representations.

\begin{table}[t]
\centering
\caption{Cross-model generalization (Few-Shot, Cascade Probing). Accuracy ($\uparrow$) for categorical features; NMAE ($\downarrow$) for Diabetes Pima. The $K{=}0 \to K{=}1$ jump confirms the Privacy Cliff across all TabFMs.}
\label{tab:cross_model}
\small
\begin{tabular}{l|cc|cc|cc|cc}
\toprule
& \multicolumn{2}{c|}{\textbf{TabPFN}} & \multicolumn{2}{c|}{\textbf{TabDPT}} & \multicolumn{2}{c|}{\textbf{Mitra}} & \multicolumn{2}{c}{\textbf{TabICL}} \\
\textbf{Dataset} & $K{=}0$ & $K{=}1$ & $K{=}0$ & $K{=}1$ & $K{=}0$ & $K{=}1$ & $K{=}0$ & $K{=}1$ \\
\midrule
Adult (Acc) & 0.550 & 0.900 & 0.930 & 0.960 & 0.860 & 0.900 & 0.950 & 0.970 \\
German (Acc) & 0.590 & 0.870 & 0.890 & 0.970 & 0.780 & 0.920 & 0.940 & 0.980 \\
Heart (Acc) & 0.890 & 0.870 & 0.880 & 0.930 & 0.870 & 0.920 & 0.890 & 0.930 \\
Diabetes (NMAE) & 0.080 & 0.070 & 0.043 & 0.005 & 0.063 & 0.020 & 0.070 & 0.032 \\
\bottomrule
\end{tabular}
\end{table}

\textbf{Detailed Results.}
\Cref{tab:cross_model} shows that all four models exhibit high recoverability across all datasets. TabICL achieves 95\% accuracy on Adult at $K{=}0$, meaning the embedding reveals nearly all sensitive attributes without any side information. The Privacy Cliff generalizes across architectures: every model shows a $K{=}0 \to K{=}1$ jump (e.g., Mitra on German: 78\% $\to$ 92\%; TabDPT on Diabetes NMAE: 0.043 $\to$ 0.005). Interestingly, TabDPT, Mitra, and TabICL show higher $K{=}0$ recoverability than TabPFN, suggesting their embeddings are more structured and thus more immediately decodable, while TabPFN's more entangled representations produce a steeper cliff.

\vspace{-0.2cm}
\subsection{RQ4: Is Recoverability Merely Tabular Correlation?}
\label{sec:exp_rq4}

\textbf{Motivation.} High recoverability could stem from correlations among tabular features rather than information encoded in the embedding. \CR{We compare Cascade with four baselines that use public features and reference data without the target embedding.}

\begin{table}[!ht]
\centering
\caption{\CR{Attribute recovery from public features or embeddings. Baselines use $K$ public features without the target embedding. Cascade uses the embedding at $K{=}0$. Accuracy ($\uparrow$) for Adult, German, and Heart, and NMAE ($\downarrow$) for Diabetes. Best per row in bold.}}
\label{tab:nonembedding_main}
\small
\setlength{\tabcolsep}{3pt}
\renewcommand{\arraystretch}{1.12}
\newcommand{\baselinecell}[1]{\makebox[31pt][c]{#1}}
\color{crcolor}
\begin{tabular}{@{}l*{9}{c}@{}}
\toprule
& \multicolumn{2}{c}{\textbf{KNN}} & \multicolumn{2}{c}{\textbf{GBDT}} & \multicolumn{2}{c}{\textbf{MICE}} & \multicolumn{2}{c}{\makebox[68pt][c]{\textbf{TabPFN-imputer}}} & \baselinecell{\textbf{Cascade}} \\
\cmidrule(lr){2-3}\cmidrule(lr){4-5}\cmidrule(lr){6-7}\cmidrule(lr){8-9}\cmidrule(l){10-10}
\textbf{Dataset} & $K{=}1$ & $K{=}4$ & $K{=}1$ & $K{=}3$ & $K{=}1$ & $K{=}3$ & $K{=}1$ & $K{=}3$ & $K{=}0$ \\
\midrule
Adult & \baselinecell{0.200} & \baselinecell{0.370} & \baselinecell{0.448} & \baselinecell{0.495} & \baselinecell{0.253} & \baselinecell{0.250} & \baselinecell{0.448} & \baselinecell{0.502} & \baselinecell{\textbf{0.650}} \\
German & \baselinecell{0.380} & \baselinecell{0.440} & \baselinecell{0.417} & \baselinecell{0.387} & \baselinecell{0.185} & \baselinecell{0.189} & \baselinecell{0.419} & \baselinecell{0.434} & \baselinecell{\textbf{0.740}} \\
Heart & \baselinecell{0.610} & \baselinecell{0.590} & \baselinecell{0.525} & \baselinecell{0.565} & \baselinecell{0.384} & \baselinecell{0.448} & \baselinecell{0.544} & \baselinecell{0.609} & \baselinecell{\textbf{0.790}} \\
Diabetes & \baselinecell{0.160} & \baselinecell{0.100} & \baselinecell{0.121} & \baselinecell{0.098} & \baselinecell{0.106} & \baselinecell{0.091} & \baselinecell{0.105} & \baselinecell{0.085} & \baselinecell{\textbf{0.080}} \\
\bottomrule
\end{tabular}
\end{table}

\textbf{Summary of Findings.} \CR{Cascade at $K{=}0$ outperforms all four baselines across the reported settings (\Cref{tab:nonembedding_main}). This supports the value of embedding information beyond recovery from revealed features alone under the evaluated baselines.}

\textbf{Detailed Results.} \CR{KNN uses five neighbors in the Shadow setting. Gradient-boosted decision trees (GBDT) predict sensitive attributes from revealed features, multiple imputation by chained equations (MICE) performs chained conditional imputation, and TabPFN-imputer uses TabPFN for attribute imputation. All four baselines use public features and reference data without the target embedding, whereas Cascade receives the embedding with no public features. Across the reported public-feature settings, Cascade exceeds the best non-embedding accuracy by 14.8 percentage points on Adult, 30.0 on German, and 18.0 on Heart. The gap is smaller on Diabetes, where Cascade achieves 0.080 NMAE compared with 0.085 for TabPFN-imputer at $K{=}3$.}

\subsection{RQ5: Can Embedding Transformations Mitigate Recoverability?}
\label{sec:exp_defense}
\textbf{Motivation.} A natural follow-up question is whether simple post-processing of embeddings before release can reduce recoverability while preserving their downstream utility. We evaluate three representative embedding-space transformations.

\begin{table}[t]
\centering
\caption{\CR{Mitigation evaluation at $K{=}0$, $S{=}\text{all}$ (Shadow, Cascade Probing). Rec is categorical recoverability ($\downarrow$), and Util is downstream $k$-NN accuracy ($\uparrow$). For Diabetes, Rec is NMAE ($\uparrow$). Arrows indicate better mitigation or preserved utility.}}
\label{tab:defense}
\normalsize
\begin{tabular}{l|cc|cc|cc|cc}
\toprule
& \multicolumn{2}{c|}{\textbf{Adult}} & \multicolumn{2}{c|}{\textbf{German}} & \multicolumn{2}{c|}{\textbf{Heart}} & \multicolumn{2}{c}{\textbf{Diabetes}} \\
\textbf{Mitigation} & Rec & Util & Rec & Util & Rec & Util & Rec & Util \\
\midrule
None & 0.932 & 0.870 & 0.758 & 0.703 & 0.812 & 0.800 & 0.056 & 0.675 \\
\midrule
Noise $\sigma{=}0.1$ & 0.839 & 0.855 & 0.693 & 0.723 & 0.753 & 0.800 & 0.067 & 0.675 \\
Noise $\sigma{=}0.5$ & 0.679 & 0.860 & 0.589 & 0.733 & 0.629 & 0.833 & 0.101 & 0.675 \\
Noise $\sigma{=}1.0$ & 0.607 & 0.855 & 0.547 & 0.723 & 0.567 & 0.800 & 0.118 & 0.675 \\
Noise $\sigma{=}5.0$ & 0.449 & 0.780 & 0.409 & 0.663 & 0.436 & 0.733 & 0.151 & 0.636 \\
\midrule
PCA $k{=}4$ & 0.734 & 0.860 & 0.637 & 0.713 & 0.666 & 0.800 & 0.083 & 0.740 \\
PCA $k{=}8$ & 0.830 & 0.865 & 0.668 & 0.723 & 0.710 & 0.800 & 0.068 & 0.701 \\
PCA $k{=}32$ & 0.921 & 0.870 & 0.741 & 0.703 & 0.798 & 0.800 & 0.057 & 0.675 \\
\midrule
KD (64-dim) & 0.953 & 0.870 & 0.807 & 0.713 & 0.858 & 0.767 & 0.023 & 0.727 \\
\bottomrule
\end{tabular}
\end{table}

\textbf{Summary of Findings.} No transformation eliminates recoverability while preserving utility. Gaussian noise at moderate levels ($\sigma{=}0.5$) offers the best tradeoff, but still leaves substantial leakage. Knowledge distillation is counterproductive, actually increasing recoverability.

\textbf{Detailed Results.}
We evaluate three embedding-space mitigations (\Cref{tab:defense}): Gaussian noise injection, PCA dimensionality reduction, and knowledge distillation (KD). Gaussian noise at $\sigma{=}0.5$ offers the best privacy/utility tradeoff, reducing recoverability by 17--25 percentage points with $k$-NN utility unchanged or slightly improved (Adult: $-$1pp; German and Heart: $+$3pp; Diabetes: 0). Aggressive noise ($\sigma{=}5.0$) reduces recoverability further but degrades utility by 4--9 percentage points. PCA $k{=}4$ provides moderate protection; $k{\ge}32$ has negligible effect. KD is counterproductive: the compressed student representation \emph{increases} recoverability by 2--5 percentage points on categorical datasets (and reduces Diabetes NMAE from 0.056 to 0.023), as the distilled embeddings concentrate task-relevant information. No mitigation eliminates recoverability while preserving embedding utility.

\subsection{Additional Analyses}

We conduct extensive ablations and additional experiments in the Appendix. \textbf{Recovery order} (\Cref{app:recovery_order}): we compare random, reverse, greedy, and exhaustive orderings, confirming that our greedy heuristic is near-optimal. \textbf{Decoder architecture} (\Cref{app:decoder_arch}): we test 7 architectures spanning a 292$\times$ parameter range (49K--14.3M); even a linear probe achieves comparable recoverability, confirming the leakage is intrinsic to the embeddings. \textbf{Per-feature cliff} (\Cref{app:per_feature_cliff}): we rank which anchor features most increase recoverability, finding that \emph{any} single feature triggers the cliff. \textbf{Iterative refinement} (\Cref{app:iterative_refinement}): a Joint-then-refine baseline improves over Joint but remains substantially below Cascade, confirming that sequential ordering, not just iteration, is what helps. \textbf{L2 normalization} (\Cref{app:l2norm}): standard post-processing does not reduce recoverability. \textbf{Target normalization} (\Cref{app:target_norm}): min-max normalization is critical for Joint but Cascade is robust without it. \CR{\textbf{High-dimensional datasets} (\Cref{app:wider_recovery}). Cascade outperforms all evaluated baselines on COIL2000 and Communities \& Crime when recovering 50 sensitive attributes.} \CR{\textbf{Computational overhead} (\Cref{app:computational_overhead}). Discovery becomes costlier with more sensitive targets, but its one-time cost is amortized across records and inference remains fast.}

\vspace{-0.2cm}
\section{Conclusion}
We presented a systematic privacy audit of TabFM embeddings as data-sharing artifacts. Our method, \textbf{Cascade Probing}, leverages the chain rule to sequentially recover sensitive attributes from embeddings. It reveals substantially higher leakage than joint probing and optimization-based inversion baselines, providing a more faithful assessment of the true privacy risk. Our central finding is the \textbf{Privacy Cliff}: a single known attribute sharply increases the recoverability of all remaining attributes. This phenomenon generalizes across four TabFM architectures (TabPFN, TabDPT, Mitra, TabICL) and multiple datasets. Our evaluation of standard embedding-space mitigations (noise injection, PCA, knowledge distillation) shows that none eliminates recoverability without significantly harming utility, indicating that post-hoc defenses are insufficient. These results show that TabFM embeddings encode highly entangled attribute information and should not be assumed safe for a privacy-preserving release without explicit auditing.

\begin{ack}
\CR{FB has received funding from the European Research Council (ERC) under the European Union’s Horizon Europe research and innovation programme (grant agreement No 101220235).}
\end{ack}

\bibliographystyle{plainnat}
\bibliography{main}

\begin{thebibliography}{45}
\providecommand{\natexlab}[1]{#1}
\providecommand{\url}[1]{\texttt{#1}}
\expandafter\ifx\csname urlstyle\endcsname\relax
  \providecommand{\doi}[1]{doi: #1}\else
  \providecommand{\doi}{doi: \begingroup \urlstyle{rm}\Url}\fi

\bibitem[Becker and Kohavi(1996)]{adult_2}
Barry Becker and Ronny Kohavi.
\newblock {Adult}.
\newblock UCI Machine Learning Repository, 1996.
\newblock {DOI}: https://doi.org/10.24432/C5XW20.

\bibitem[Bishop(2006)]{bishop2007}
Christopher~M. Bishop.
\newblock \emph{Pattern Recognition and Machine Learning}.
\newblock Springer, Berlin, 2006.
\newblock ISBN 9780387310732.

\bibitem[Borisov et~al.(2023)Borisov, Sessler, Leemann, Pawelczyk, and
  Kasneci]{borisov2023language}
Vadim Borisov, Kathrin Sessler, Tobias Leemann, Martin Pawelczyk, and Gjergji
  Kasneci.
\newblock Language models are realistic tabular data generators.
\newblock In \emph{The Eleventh International Conference on Learning
  Representations}, 2023.
\newblock URL \url{https://openreview.net/forum?id=cEygmQNOeI}.

\bibitem[Carlini et~al.(2021)Carlini, Tram{\`e}r, Wallace, Jagielski,
  Herbert-Voss, Lee, Roberts, Brown, Song, Erlingsson, Oprea, and
  Raffel]{carlini2021extracting}
Nicholas Carlini, Florian Tram{\`e}r, Eric Wallace, Matthew Jagielski, Ariel
  Herbert-Voss, Katherine Lee, Adam Roberts, Tom~B. Brown, Dawn Song, {\'U}lfar
  Erlingsson, Alina Oprea, and Colin Raffel.
\newblock Extracting training data from large language models.
\newblock In \emph{30th USENIX Security Symposium (USENIX Security 2021)},
  pages 2633--2650. USENIX Association, 2021.

\bibitem[Carlini et~al.(2023)Carlini, Hayes, Nasr, Jagielski, Sehwag,
  Tram{\`e}r, Balle, Ippolito, and Wallace]{carlini2023extracting}
Nicholas Carlini, Jamie Hayes, Milad Nasr, Matthew Jagielski, Vikash Sehwag,
  Florian Tram{\`e}r, Borja Balle, Daphne Ippolito, and Eric Wallace.
\newblock Extracting training data from diffusion models.
\newblock In \emph{32nd USENIX Security Symposium (USENIX Security 2023)},
  pages 5253--5270. USENIX Association, 2023.

\bibitem[Ding et~al.(2021)Ding, Hardt, Miller, and Schmidt]{ding2021retiring}
Frances Ding, Moritz Hardt, John Miller, and Ludwig Schmidt.
\newblock Retiring adult: New datasets for fair machine learning.
\newblock \emph{Advances in Neural Information Processing Systems}, 34, 2021.

\bibitem[Erickson et~al.(2026)Erickson, Purucker, Tschalzev, Holzm{\"u}ller,
  Desai, Salinas, and Hutter]{erickson2026tabarena}
Nick Erickson, Lennart Purucker, Andrej Tschalzev, David Holzm{\"u}ller,
  Prateek Desai, David Salinas, and Frank Hutter.
\newblock Tabarena: A living benchmark for machine learning on tabular data.
\newblock \emph{Advances in Neural Information Processing Systems}, 38, 2026.

\bibitem[Fredrikson et~al.(2015)Fredrikson, Jha, and
  Ristenpart]{10.1145/2810103.2813677}
Matt Fredrikson, Somesh Jha, and Thomas Ristenpart.
\newblock Model inversion attacks that exploit confidence information and basic
  countermeasures.
\newblock In \emph{Proceedings of the 22nd ACM SIGSAC Conference on Computer
  and Communications Security}, CCS '15, page 1322–1333, New York, NY, USA,
  2015. Association for Computing Machinery.
\newblock ISBN 9781450338325.
\newblock \doi{10.1145/2810103.2813677}.
\newblock URL \url{https://doi.org/10.1145/2810103.2813677}.

\bibitem[Fredrikson et~al.(2014)Fredrikson, Lantz, Jha, Lin, Page, and
  Ristenpart]{10.5555/2671225.2671227}
Matthew Fredrikson, Eric Lantz, Somesh Jha, Simon Lin, David Page, and Thomas
  Ristenpart.
\newblock Privacy in pharmacogenetics: an end-to-end case study of personalized
  warfarin dosing.
\newblock In \emph{Proceedings of the 23rd USENIX Conference on Security
  Symposium}, SEC'14, page 17–32, USA, 2014. USENIX Association.
\newblock ISBN 9781931971157.

\bibitem[{Google Cloud}(2025)]{google2025bigquery}
{Google Cloud}.
\newblock Bigquery ml: The ml.generate\_embedding function.
\newblock
  \url{https://cloud.google.com/bigquery/docs/reference/standard-sql/bigqueryml-syntax-generate-embedding},
  2025.

\bibitem[Grinsztajn et~al.(2025)Grinsztajn, Flöge, Key, Birkel, Jund, Roof,
  Jäger, Safaric, Alessi, Hayler, Manium, Yu, Jablonski, Hoo, Garg, Robertson,
  Bühler, Moroshan, Purucker, Cornu, Wehrhahn, Bonetto, Schölkopf, Gambhir,
  Hollmann, and Hutter]{grinsztajn2025tabpfn}
Léo Grinsztajn, Klemens Flöge, Oscar Key, Felix Birkel, Philipp Jund, Brendan
  Roof, Benjamin Jäger, Dominik Safaric, Simone Alessi, Adrian Hayler, Mihir
  Manium, Rosen Yu, Felix Jablonski, Shi~Bin Hoo, Anurag Garg, Jake Robertson,
  Magnus Bühler, Vladyslav Moroshan, Lennart Purucker, Clara Cornu,
  Lilly~Charlotte Wehrhahn, Alessandro Bonetto, Bernhard Schölkopf, Sauraj
  Gambhir, Noah Hollmann, and Frank Hutter.
\newblock Tabpfn-2.5: Advancing the state of the art in tabular foundation
  models, 2025.
\newblock URL \url{https://arxiv.org/abs/2511.08667}.

\bibitem[Gulati and Roysdon(2023)]{gulati2023tabmt}
Manbir~S Gulati and Paul~F Roysdon.
\newblock Tab{MT}: Generating tabular data with masked transformers.
\newblock In \emph{Thirty-seventh Conference on Neural Information Processing
  Systems}, 2023.
\newblock URL \url{https://openreview.net/forum?id=qs4swxtIAQ}.

\bibitem[Gulrajani et~al.(2017)Gulrajani, Ahmed, Arjovsky, Dumoulin, and
  Courville]{gulrajani2017improved}
Ishaan Gulrajani, Faruk Ahmed, Martin Arjovsky, Vincent Dumoulin, and Aaron~C
  Courville.
\newblock Improved training of {W}asserstein {GAN}s.
\newblock In \emph{Advances in Neural Information Processing Systems},
  volume~30, 2017.

\bibitem[Hegselmann et~al.(2023)Hegselmann, Buendia, Lang, Agrawal, Jiang, and
  Sontag]{hegselmann2023tabllm}
Stefan Hegselmann, Alejandro Buendia, Hunter Lang, Monica Agrawal, Xiaoyi
  Jiang, and David Sontag.
\newblock Tabllm: Few-shot classification of tabular data with large language
  models.
\newblock In \emph{International Conference on Artificial Intelligence and
  Statistics}, pages 5549--5581. PMLR, 2023.

\bibitem[Hofmann(1994)]{statlog_(german_credit_data)_144}
Hans Hofmann.
\newblock {Statlog (German Credit Data)}.
\newblock UCI Machine Learning Repository, 1994.
\newblock {DOI}: https://doi.org/10.24432/C5NC77.

\bibitem[Hollmann et~al.(2023)Hollmann, M{\"u}ller, Eggensperger, and
  Hutter]{hollmann2023tabpfn}
Noah Hollmann, Samuel M{\"u}ller, Katharina Eggensperger, and Frank Hutter.
\newblock Tab{PFN}: A transformer that solves small tabular classification
  problems in a second.
\newblock In \emph{The Eleventh International Conference on Learning
  Representations}, 2023.
\newblock URL \url{https://openreview.net/forum?id=cp5PvcI6w8_}.

\bibitem[Hollmann et~al.(2025)Hollmann, M{\"u}ller, Purucker, Krishnakumar,
  K{\"o}rfer, Hoo, Schirrmeister, and Hutter]{hollmann2025tabpfn}
Noah Hollmann, Samuel M{\"u}ller, Lennart Purucker, Arjun Krishnakumar, Max
  K{\"o}rfer, Shi~Bin Hoo, Robin~Tibor Schirrmeister, and Frank Hutter.
\newblock Accurate predictions on small data with a tabular foundation model.
\newblock \emph{Nature}, 637:\penalty0 319--326, 01 2025.
\newblock \doi{10.1038/s41586-024-08328-6}.
\newblock URL \url{https://www.nature.com/articles/s41586-024-08328-6}.

\bibitem[Janosi et~al.(1989)Janosi, Steinbrunn, Pfisterer, and
  Detrano]{heart_disease_45}
Andras Janosi, William Steinbrunn, Matthias Pfisterer, and Robert Detrano.
\newblock {Heart Disease}.
\newblock UCI Machine Learning Repository, 1989.
\newblock {DOI}: https://doi.org/10.24432/C52P4X.

\bibitem[Jayaraman and Evans(2022)]{Jayaraman_AreAttri}
Bargav Jayaraman and David Evans.
\newblock Are attribute inference attacks just imputation?
\newblock In \emph{Proceedings of the 2022 ACM SIGSAC Conference on Computer
  and Communications Security}, CCS '22, page 1569–1582, New York, NY, USA,
  2022. Association for Computing Machinery.
\newblock ISBN 9781450394505.
\newblock \doi{10.1145/3548606.3560663}.
\newblock URL \url{https://doi.org/10.1145/3548606.3560663}.

\bibitem[Jia and Gong(2018)]{10.5555/3277203.3277242}
Jinyuan Jia and Neil~Zhenqiang Gong.
\newblock Attriguard: a practical defense against attribute inference attacks
  via adversarial machine learning.
\newblock In \emph{Proceedings of the 27th USENIX Conference on Security
  Symposium}, SEC'18, page 513–529, USA, 2018. USENIX Association.
\newblock ISBN 9781931971461.

\bibitem[Jia et~al.(2017)Jia, Wang, Zhang, and Gong]{10.1145/3038912.3052695}
Jinyuan Jia, Binghui Wang, Le~Zhang, and Neil~Zhenqiang Gong.
\newblock Attriinfer: Inferring user attributes in online social networks using
  markov random fields.
\newblock In \emph{Proceedings of the 26th International Conference on World
  Wide Web}, WWW '17, page 1561–1569, Republic and Canton of Geneva, CHE,
  2017. International World Wide Web Conferences Steering Committee.
\newblock ISBN 9781450349130.
\newblock \doi{10.1145/3038912.3052695}.
\newblock URL \url{https://doi.org/10.1145/3038912.3052695}.

\bibitem[Kosinski et~al.(2013)Kosinski, Stillwell, and
  Graepel]{doi:10.1073/pnas.1218772110}
Michal Kosinski, David Stillwell, and Thore Graepel.
\newblock Private traits and attributes are predictable from digital records of
  human behavior.
\newblock \emph{Proceedings of the National Academy of Sciences}, 110\penalty0
  (15):\penalty0 5802--5805, 2013.
\newblock \doi{10.1073/pnas.1218772110}.
\newblock URL \url{https://www.pnas.org/doi/abs/10.1073/pnas.1218772110}.

\bibitem[Locatello et~al.(2019)Locatello, Abbati, Rainforth, Bauer,
  Sch\"{o}lkopf, and Bachem]{LocatelloFairness}
Francesco Locatello, Gabriele Abbati, Tom Rainforth, Stefan Bauer, Bernhard
  Sch\"{o}lkopf, and Olivier Bachem.
\newblock \emph{On the fairness of disentangled representations}.
\newblock Curran Associates Inc., Red Hook, NY, USA, 2019.

\bibitem[Ma et~al.(2025)Ma, Thomas, Hosseinzadeh, Labach, Cresswell, Golestan,
  Yu, Caterini, and Volkovs]{ma2025tabdpt}
Junwei Ma, Valentin Thomas, Rasa Hosseinzadeh, Alex Labach, Jesse~C. Cresswell,
  Keyvan Golestan, Guangwei Yu, Anthony~L. Caterini, and Maksims Volkovs.
\newblock Tab{DPT}: Scaling tabular foundation models on real data.
\newblock In \emph{The Thirty-ninth Annual Conference on Neural Information
  Processing Systems}, 2025.
\newblock URL \url{https://openreview.net/forum?id=pIZxEOZCId}.

\bibitem[Mehnaz et~al.(2022)Mehnaz, Dibbo, Kabir, Li, and Bertino]{280036}
Shagufta Mehnaz, Sayanton~V. Dibbo, Ehsanul Kabir, Ninghui Li, and Elisa
  Bertino.
\newblock Are your sensitive attributes private? novel model inversion
  attribute inference attacks on classification models.
\newblock In \emph{31st USENIX Security Symposium (USENIX Security 22)}, pages
  4579--4596, Boston, MA, August 2022. USENIX Association.
\newblock ISBN 978-1-939133-31-1.
\newblock URL
  \url{https://www.usenix.org/conference/usenixsecurity22/presentation/mehnaz}.

\bibitem[Morris et~al.(2023)Morris, Kuleshov, Shmatikov, and
  Rush]{morris-etal-2023-text}
John Morris, Volodymyr Kuleshov, Vitaly Shmatikov, and Alexander Rush.
\newblock Text embeddings reveal (almost) as much as text.
\newblock In Houda Bouamor, Juan Pino, and Kalika Bali, editors,
  \emph{Proceedings of the 2023 Conference on Empirical Methods in Natural
  Language Processing}, pages 12448--12460, Singapore, December 2023.
  Association for Computational Linguistics.
\newblock \doi{10.18653/v1/2023.emnlp-main.765}.
\newblock URL \url{https://aclanthology.org/2023.emnlp-main.765/}.

\bibitem[of~Diabetes et~al.(1990)of~Diabetes, Digestive, and
  Diseases]{pima_diabetes_dataset}
National~Institute of~Diabetes, Digestive, and Kidney Diseases.
\newblock {Pima Indians Diabetes Database}.
\newblock UCI Machine Learning Repository, 1990.

\bibitem[{PriorLabs}(2025)]{priorlabs2026embeddings}
{PriorLabs}.
\newblock Tabpfn capabilities: Embeddings.
\newblock \url{https://docs.priorlabs.ai/capabilities/embeddings}, 2025.

\bibitem[Putten(2000)]{coil2000_125}
Peter Putten.
\newblock Insurance company benchmark ({COIL} 2000).
\newblock UCI Machine Learning Repository, 2000.
\newblock URL \url{https://doi.org/10.24432/C5630S}.
\newblock Dataset.

\bibitem[QU et~al.(2025)QU, Holzm{\"u}ller, Varoquaux, and
  Morvan]{qu2025tabicl}
Jingang QU, David Holzm{\"u}ller, Ga{\"e}l Varoquaux, and Marine~Le Morvan.
\newblock Tab{ICL}: A tabular foundation model for in-context learning on large
  data.
\newblock In \emph{Forty-second International Conference on Machine Learning},
  2025.
\newblock URL \url{https://openreview.net/forum?id=0VvD1PmNzM}.

\bibitem[Redmond(2002)]{communities_crime_183}
Michael Redmond.
\newblock Communities and crime.
\newblock UCI Machine Learning Repository, 2002.
\newblock URL \url{https://doi.org/10.24432/C53W3X}.
\newblock Dataset.

\bibitem[Shokri et~al.(2017)Shokri, Stronati, Song, and
  Shmatikov]{Shokri2016MembershipIA}
Reza Shokri, Marco Stronati, Congzheng Song, and Vitaly Shmatikov.
\newblock {Membership Inference Attacks Against Machine Learning Models}.
\newblock In \emph{2017 IEEE Symposium on Security and Privacy (SP)}, pages
  3--18. IEEE Computer Society, 2017.
\newblock \doi{10.1109/SP.2017.41}.
\newblock URL \url{https://doi.ieeecomputersociety.org/10.1109/SP.2017.41}.

\bibitem[Solatorio and Dupriez(2023)]{solatorio2023realtabformer}
Aivin~V. Solatorio and Olivier Dupriez.
\newblock Realtabformer: Generating realistic relational and tabular data using
  transformers.
\newblock \emph{arXiv preprint arXiv:2302.02041}, 2023.

\bibitem[Song and Raghunathan(2020{\natexlab{a}})]{10.1145/3372297.3417270}
Congzheng Song and Ananth Raghunathan.
\newblock Information leakage in embedding models.
\newblock In \emph{Proceedings of the 2020 ACM SIGSAC Conference on Computer
  and Communications Security}, CCS '20, page 377–390, New York, NY, USA,
  2020{\natexlab{a}}. Association for Computing Machinery.
\newblock ISBN 9781450370899.
\newblock \doi{10.1145/3372297.3417270}.
\newblock URL \url{https://doi.org/10.1145/3372297.3417270}.

\bibitem[Song and Raghunathan(2020{\natexlab{b}})]{songEmbed}
Congzheng Song and Ananth Raghunathan.
\newblock Information leakage in embedding models.
\newblock In \emph{Proceedings of the 2020 ACM SIGSAC Conference on Computer
  and Communications Security}, CCS '20, page 377–390, New York, NY, USA,
  2020{\natexlab{b}}. Association for Computing Machinery.
\newblock ISBN 9781450370899.
\newblock \doi{10.1145/3372297.3417270}.
\newblock URL \url{https://doi.org/10.1145/3372297.3417270}.

\bibitem[Staab et~al.(2024)Staab, Vero, Balunovic, and Vechev]{staab2024beyond}
Robin Staab, Mark Vero, Mislav Balunovic, and Martin Vechev.
\newblock Beyond memorization: Violating privacy via inference with large
  language models.
\newblock In \emph{The Twelfth International Conference on Learning
  Representations}, 2024.
\newblock URL \url{https://openreview.net/forum?id=kmn0BhQk7p}.

\bibitem[Thomas et~al.(2024)Thomas, Ma, Hosseinzadeh, Golestan, Yu, Volkovs,
  and Caterini]{thomas2024retrieval}
Valentin Thomas, Junwei Ma, Rasa Hosseinzadeh, Keyvan Golestan, Guangwei Yu,
  Maksims Volkovs, and Anthony~L. Caterini.
\newblock Retrieval \& fine-tuning for in-context tabular models.
\newblock In \emph{The Thirty-eighth Annual Conference on Neural Information
  Processing Systems}, 2024.
\newblock URL \url{https://openreview.net/forum?id=337dHOexCM}.

\bibitem[Wei et~al.(2022)Wei, Wang, Schuurmans, Bosma, Ichter, Xia, Chi, Le,
  and Zhou]{10.5555/3600270.3602070}
Jason Wei, Xuezhi Wang, Dale Schuurmans, Maarten Bosma, Brian Ichter, Fei Xia,
  Ed~H. Chi, Quoc~V. Le, and Denny Zhou.
\newblock Chain-of-thought prompting elicits reasoning in large language
  models.
\newblock In \emph{Proceedings of the 36th International Conference on Neural
  Information Processing Systems}, NIPS '22, Red Hook, NY, USA, 2022. Curran
  Associates Inc.
\newblock ISBN 9781713871088.

\bibitem[Yang et~al.(2025)Yang, Chen, Lu, Duan, and Bao]{yang2025uifv}
Jirui Yang, Peng Chen, Zhihui Lu, Qiang Duan, and Yubing Bao.
\newblock {UIFV}: Data reconstruction attack in vertical federated learning.
\newblock In \emph{2025 IEEE International Conference on Web Services (ICWS)},
  pages 130--140. IEEE, 2025.
\newblock \doi{10.1109/ICWS67624.2025.00026}.

\bibitem[Ye et~al.(2025)Ye, Liu, and Chao]{ye2025closerlooktabpfnv2}
Han-Jia Ye, Si-Yang Liu, and Wei-Lun Chao.
\newblock A closer look at tabpfn v2: Understanding its strengths and extending
  its capabilities.
\newblock In \emph{The Thirty-ninth Annual Conference on Neural Information
  Processing Systems}, 2025.
\newblock URL \url{https://arxiv.org/abs/2502.17361}.

\bibitem[Yeh et~al.(2025)Yeh, Saini, Dai, Fan, Jain, Fan, Sun, Wang, Pan, Dou,
  Chen, Rakesh, Wang, Zheng, and
  Das]{yeh2025treasuretransformerbasedfoundationmodel}
Chin-Chia~Michael Yeh, Uday~Singh Saini, Xin Dai, Xiran Fan, Shubham Jain,
  Yujie Fan, Jiarui Sun, Junpeng Wang, Menghai Pan, Yingtong Dou, Yuzhong Chen,
  Vineeth Rakesh, Liang Wang, Yan Zheng, and Mahashweta Das.
\newblock Treasure: The visa payment foundation model for high-volume
  transaction understanding, 2025.
\newblock URL \url{https://arxiv.org/abs/2511.19693}.

\bibitem[Zhang et~al.(2024)Zhang, Zhang, Shen, Srinivasan, Qin, Faloutsos,
  Rangwala, and Karypis]{zhang2024mixedtype}
Hengrui Zhang, Jiani Zhang, Zhengyuan Shen, Balasubramaniam Srinivasan, Xiao
  Qin, Christos Faloutsos, Huzefa Rangwala, and George Karypis.
\newblock Mixed-type tabular data synthesis with score-based diffusion in
  latent space.
\newblock In \emph{The Twelfth International Conference on Learning
  Representations}, 2024.
\newblock URL \url{https://openreview.net/forum?id=4Ay23yeuz0}.

\bibitem[Zhang et~al.(2025)Zhang, Maddix, Yin, Erickson, Ansari, Han, Zhang,
  Akoglu, Faloutsos, Mahoney, Hu, Rangwala, Karypis, and Wang]{zhang2025mitra}
Xiyuan Zhang, Danielle~C. Maddix, Junming Yin, Nick Erickson, Abdul~Fatir
  Ansari, Boran Han, Shuai Zhang, Leman Akoglu, Christos Faloutsos, Michael~W.
  Mahoney, Cuixiong Hu, Huzefa Rangwala, George Karypis, and Bernie Wang.
\newblock Mitra: Mixed synthetic priors for enhancing tabular foundation
  models.
\newblock In \emph{The Thirty-ninth Annual Conference on Neural Information
  Processing Systems}, 2025.
\newblock URL \url{https://openreview.net/forum?id=t8YRsWY6HM}.

\bibitem[Zhang et~al.(2020)Zhang, Jia, Pei, Wang, Li, and
  Song]{Zhang2020TheSecretRevealer}
Yuheng Zhang, Ruoxi Jia, Hengzhi Pei, Wenxiao Wang, Bo~Li, and Dawn Song.
\newblock The secret revealer: Generative model-inversion attacks against deep
  neural networks.
\newblock In \emph{Proceedings of the IEEE/CVF Conference on Computer Vision
  and Pattern Recognition}, pages 253--261, 2020.

\bibitem[Zheleva and Getoor(2009)]{10.1145/1526709.1526781}
Elena Zheleva and Lise Getoor.
\newblock To join or not to join: the illusion of privacy in social networks
  with mixed public and private user profiles.
\newblock In \emph{Proceedings of the 18th International Conference on World
  Wide Web}, WWW '09, page 531–540, New York, NY, USA, 2009. Association for
  Computing Machinery.
\newblock ISBN 9781605584874.
\newblock \doi{10.1145/1526709.1526781}.
\newblock URL \url{https://doi.org/10.1145/1526709.1526781}.

\end{thebibliography}

\newpage
\section*{NeurIPS Paper Checklist}

\begin{enumerate}

\item {\bf Claims}
    \item[] Question: Do the main claims made in the abstract and introduction accurately reflect the paper's contributions and scope?
    \item[] Answer: \answerYes{}
    \item[] Justification: The abstract and introduction (Section~1) clearly state the three main contributions: Cascade Probing, the Privacy Cliff phenomenon, and the systematic cross-model audit. All claims are supported by experimental results in Section~5 across four TabFMs and \CR{ten} datasets.
    \item[] Guidelines:
    \begin{itemize}
        \item The answer \answerNA{} means that the abstract and introduction do not include the claims made in the paper.
        \item The abstract and/or introduction should clearly state the claims made, including the contributions made in the paper and important assumptions and limitations. A \answerNo{} or \answerNA{} answer to this question will not be perceived well by the reviewers.
        \item The claims made should match theoretical and experimental results, and reflect how much the results can be expected to generalize to other settings.
        \item It is fine to include aspirational goals as motivation as long as it is clear that these goals are not attained by the paper.
    \end{itemize}

\item {\bf Limitations}
    \item[] Question: Does the paper discuss the limitations of the work performed by the authors?
    \item[] Answer: \answerYes{}
    \item[] Justification: The Impact Statement and Limitations section (Appendix~A) includes a dedicated \textbf{Limitations} paragraph discussing the scope and open problems of our work.
    \item[] Guidelines:
    \begin{itemize}
        \item The answer \answerNA{} means that the paper has no limitation while the answer \answerNo{} means that the paper has limitations, but those are not discussed in the paper. 
        \item The authors are encouraged to create a separate ``Limitations'' section in their paper.
        \item The paper should point out any strong assumptions and how robust the results are to violations of these assumptions (e.g., independence assumptions, noiseless settings, model well-specification, asymptotic approximations only holding locally). The authors should reflect on how these assumptions might be violated in practice and what the implications would be.
        \item The authors should reflect on the scope of the claims made, e.g., if the approach was only tested on a few datasets or with a few runs. In general, empirical results often depend on implicit assumptions, which should be articulated.
        \item The authors should reflect on the factors that influence the performance of the approach. For example, a facial recognition algorithm may perform poorly when image resolution is low or images are taken in low lighting. Or a speech-to-text system might not be used reliably to provide closed captions for online lectures because it fails to handle technical jargon.
        \item The authors should discuss the computational efficiency of the proposed algorithms and how they scale with dataset size.
        \item If applicable, the authors should discuss possible limitations of their approach to address problems of privacy and fairness.
        \item While the authors might fear that complete honesty about limitations might be used by reviewers as grounds for rejection, a worse outcome might be that reviewers discover limitations that aren't acknowledged in the paper. The authors should use their best judgment and recognize that individual actions in favor of transparency play an important role in developing norms that preserve the integrity of the community. Reviewers will be specifically instructed to not penalize honesty concerning limitations.
    \end{itemize}

\item {\bf Theory assumptions and proofs}
    \item[] Question: For each theoretical result, does the paper provide the full set of assumptions and a complete (and correct) proof?
    \item[] Answer: \answerNA{}
    \item[] Justification: The paper is primarily empirical and does not include formal theorems or proofs. The chain-rule decomposition in Section~4 is a standard probabilistic identity used to motivate the method design, not a novel theoretical result.
    \item[] Guidelines:
    \begin{itemize}
        \item The answer \answerNA{} means that the paper does not include theoretical results. 
        \item All the theorems, formulas, and proofs in the paper should be numbered and cross-referenced.
        \item All assumptions should be clearly stated or referenced in the statement of any theorems.
        \item The proofs can either appear in the main paper or the supplemental material, but if they appear in the supplemental material, the authors are encouraged to provide a short proof sketch to provide intuition. 
        \item Inversely, any informal proof provided in the core of the paper should be complemented by formal proofs provided in appendix or supplemental material.
        \item Theorems and Lemmas that the proof relies upon should be properly referenced. 
    \end{itemize}

    \item {\bf Experimental result reproducibility}
    \item[] Question: Does the paper fully disclose all the information needed to reproduce the main experimental results of the paper to the extent that it affects the main claims and/or conclusions of the paper (regardless of whether the code and data are provided or not)?
    \item[] Answer: \answerYes{}
    \item[] Justification: Section~5 describes the experimental setup including datasets, models, metrics, and baselines. Appendix~\ref{app:implementation_details} provides full decoder architecture, training hyperparameters (optimizer, learning rate, batch size, epochs), data splits, and evaluation protocol. Appendix~\ref{app:llm_prompts} includes the LLM prompt templates used for synthetic data generation.
    \item[] Guidelines:
    \begin{itemize}
        \item The answer \answerNA{} means that the paper does not include experiments.
        \item If the paper includes experiments, a \answerNo{} answer to this question will not be perceived well by the reviewers: Making the paper reproducible is important, regardless of whether the code and data are provided or not.
        \item If the contribution is a dataset and\slash or model, the authors should describe the steps taken to make their results reproducible or verifiable. 
        \item Depending on the contribution, reproducibility can be accomplished in various ways. For example, if the contribution is a novel architecture, describing the architecture fully might suffice, or if the contribution is a specific model and empirical evaluation, it may be necessary to either make it possible for others to replicate the model with the same dataset, or provide access to the model. In general. releasing code and data is often one good way to accomplish this, but reproducibility can also be provided via detailed instructions for how to replicate the results, access to a hosted model (e.g., in the case of a large language model), releasing of a model checkpoint, or other means that are appropriate to the research performed.
        \item While NeurIPS does not require releasing code, the conference does require all submissions to provide some reasonable avenue for reproducibility, which may depend on the nature of the contribution. For example
        \begin{enumerate}
            \item If the contribution is primarily a new algorithm, the paper should make it clear how to reproduce that algorithm.
            \item If the contribution is primarily a new model architecture, the paper should describe the architecture clearly and fully.
            \item If the contribution is a new model (e.g., a large language model), then there should either be a way to access this model for reproducing the results or a way to reproduce the model (e.g., with an open-source dataset or instructions for how to construct the dataset).
            \item We recognize that reproducibility may be tricky in some cases, in which case authors are welcome to describe the particular way they provide for reproducibility. In the case of closed-source models, it may be that access to the model is limited in some way (e.g., to registered users), but it should be possible for other researchers to have some path to reproducing or verifying the results.
        \end{enumerate}
    \end{itemize}

\item {\bf Open access to data and code}
    \item[] Question: Does the paper provide open access to the data and code, with sufficient instructions to faithfully reproduce the main experimental results, as described in supplemental material?
    \item[] Answer: \answerYes{}
    \item[] Justification: Code is included as supplementary material. All datasets used (Adult, German Credit, Heart Disease, Diabetes Pima, ACS Census via folktables) are publicly available. The TabFM models (TabPFN, TabDPT, Mitra, TabICL) are publicly released by their respective authors.
    \item[] Guidelines:
    \begin{itemize}
        \item The answer \answerNA{} means that paper does not include experiments requiring code.
        \item Please see the NeurIPS code and data submission guidelines (\url{https://neurips.cc/public/guides/CodeSubmissionPolicy}) for more details.
        \item While we encourage the release of code and data, we understand that this might not be possible, so \answerNo{} is an acceptable answer. Papers cannot be rejected simply for not including code, unless this is central to the contribution (e.g., for a new open-source benchmark).
        \item The instructions should contain the exact command and environment needed to run to reproduce the results. See the NeurIPS code and data submission guidelines (\url{https://neurips.cc/public/guides/CodeSubmissionPolicy}) for more details.
        \item The authors should provide instructions on data access and preparation, including how to access the raw data, preprocessed data, intermediate data, and generated data, etc.
        \item The authors should provide scripts to reproduce all experimental results for the new proposed method and baselines. If only a subset of experiments are reproducible, they should state which ones are omitted from the script and why.
        \item At submission time, to preserve anonymity, the authors should release anonymized versions (if applicable).
        \item Providing as much information as possible in supplemental material (appended to the paper) is recommended, but including URLs to data and code is permitted.
    \end{itemize}

\item {\bf Experimental setting/details}
    \item[] Question: Does the paper specify all the training and test details (e.g., data splits, hyperparameters, how they were chosen, type of optimizer) necessary to understand the results?
    \item[] Answer: \answerYes{}
    \item[] Justification: Section~5 describes the evaluation scenarios, metrics, and baselines. Appendix~\ref{app:implementation_details} provides complete details: decoder architecture (3-layer MLP with specific dimensions), optimizer (AdamW), learning rate ($10^{-3}$), batch size (64), epochs (100 with early stopping), data splits (40/50/10 for Shadow; 80/20 for decoder training/validation), and LLM generation hyperparameters.
    \item[] Guidelines:
    \begin{itemize}
        \item The answer \answerNA{} means that the paper does not include experiments.
        \item The experimental setting should be presented in the core of the paper to a level of detail that is necessary to appreciate the results and make sense of them.
        \item The full details can be provided either with the code, in appendix, or as supplemental material.
    \end{itemize}

\item {\bf Experiment statistical significance}
    \item[] Question: Does the paper report error bars suitably and correctly defined or other appropriate information about the statistical significance of the experiments?
    \item[] Answer: \answerYes{}
    \item[] Justification: The main results (Tables~\ref{tab:k0_comparison},~\ref{tab:data_efficiency}) are averaged over all $S$ (number of sensitive attributes). The recovery order ablation (Table~\ref{tab:recovery_order}, Appendix~\ref{app:recovery_order}) reports standard deviations ($\pm$ std) for random orderings over 5 permutations.
    \item[] Guidelines:
    \begin{itemize}
        \item The answer \answerNA{} means that the paper does not include experiments.
        \item The authors should answer \answerYes{} if the results are accompanied by error bars, confidence intervals, or statistical significance tests, at least for the experiments that support the main claims of the paper.
        \item The factors of variability that the error bars are capturing should be clearly stated (for example, train/test split, initialization, random drawing of some parameter, or overall run with given experimental conditions).
        \item The method for calculating the error bars should be explained (closed form formula, call to a library function, bootstrap, etc.)
        \item The assumptions made should be given (e.g., Normally distributed errors).
        \item It should be clear whether the error bar is the standard deviation or the standard error of the mean.
        \item It is OK to report 1-sigma error bars, but one should state it. The authors should preferably report a 2-sigma error bar than state that they have a 96\% CI, if the hypothesis of Normality of errors is not verified.
        \item For asymmetric distributions, the authors should be careful not to show in tables or figures symmetric error bars that would yield results that are out of range (e.g., negative error rates).
        \item If error bars are reported in tables or plots, the authors should explain in the text how they were calculated and reference the corresponding figures or tables in the text.
    \end{itemize}

\item {\bf Experiments compute resources}
    \item[] Question: For each experiment, does the paper provide sufficient information on the computer resources (type of compute workers, memory, time of execution) needed to reproduce the experiments?
    \item[] Answer: \answerYes{}
    \item[] Justification: Appendix~\ref{app:computational_overhead} reports wall-clock times for Strategy Discovery and per-record inference on an NVIDIA A100 GPU, broken down by the number of sensitive attributes $S$.
    \item[] Guidelines:
    \begin{itemize}
        \item The answer \answerNA{} means that the paper does not include experiments.
        \item The paper should indicate the type of compute workers CPU or GPU, internal cluster, or cloud provider, including relevant memory and storage.
        \item The paper should provide the amount of compute required for each of the individual experimental runs as well as estimate the total compute. 
        \item The paper should disclose whether the full research project required more compute than the experiments reported in the paper (e.g., preliminary or failed experiments that didn't make it into the paper). 
    \end{itemize}
    
\item {\bf Code of ethics}
    \item[] Question: Does the research conducted in the paper conform, in every respect, with the NeurIPS Code of Ethics \url{https://neurips.cc/public/EthicsGuidelines}?
    \item[] Answer: \answerYes{}
    \item[] Justification: We have reviewed the NeurIPS Code of Ethics. Our work is a privacy audit designed to expose vulnerabilities in TabFM embeddings and motivate stronger protections. We discuss dual-use risks in the Impact Statement and Limitations section (Appendix~A). All datasets used are publicly available benchmarks.
    \item[] Guidelines:
    \begin{itemize}
        \item The answer \answerNA{} means that the authors have not reviewed the NeurIPS Code of Ethics.
        \item If the authors answer \answerNo, they should explain the special circumstances that require a deviation from the Code of Ethics.
        \item The authors should make sure to preserve anonymity (e.g., if there is a special consideration due to laws or regulations in their jurisdiction).
    \end{itemize}

\item {\bf Broader impacts}
    \item[] Question: Does the paper discuss both potential positive societal impacts and negative societal impacts of the work performed?
    \item[] Answer: \answerYes{}
    \item[] Justification: The Impact Statement and Limitations section (Appendix~A) discusses both positive impacts (enabling privacy auditing, motivating stronger protections) and negative impacts (potential misuse of the audit methodology to recover sensitive attributes). It also discusses dual-use risks of LLM-based synthetic data for auditing.
    \item[] Guidelines:
    \begin{itemize}
        \item The answer \answerNA{} means that there is no societal impact of the work performed.
        \item If the authors answer \answerNA{} or \answerNo, they should explain why their work has no societal impact or why the paper does not address societal impact.
        \item Examples of negative societal impacts include potential malicious or unintended uses (e.g., disinformation, generating fake profiles, surveillance), fairness considerations (e.g., deployment of technologies that could make decisions that unfairly impact specific groups), privacy considerations, and security considerations.
        \item The conference expects that many papers will be foundational research and not tied to particular applications, let alone deployments. However, if there is a direct path to any negative applications, the authors should point it out. For example, it is legitimate to point out that an improvement in the quality of generative models could be used to generate Deepfakes for disinformation. On the other hand, it is not needed to point out that a generic algorithm for optimizing neural networks could enable people to train models that generate Deepfakes faster.
        \item The authors should consider possible harms that could arise when the technology is being used as intended and functioning correctly, harms that could arise when the technology is being used as intended but gives incorrect results, and harms following from (intentional or unintentional) misuse of the technology.
        \item If there are negative societal impacts, the authors could also discuss possible mitigation strategies (e.g., gated release of models, providing defenses in addition to attacks, mechanisms for monitoring misuse, mechanisms to monitor how a system learns from feedback over time, improving the efficiency and accessibility of ML).
    \end{itemize}
    
\item {\bf Safeguards}
    \item[] Question: Does the paper describe safeguards that have been put in place for responsible release of data or models that have a high risk for misuse (e.g., pre-trained language models, image generators, or scraped datasets)?
    \item[] Answer: \answerNA{}
    \item[] Justification: The paper does not release pre-trained models or scraped datasets. The released audit framework is a diagnostic tool designed to help data owners evaluate embedding privacy before deployment, analogous to standard security auditing tools.
    \item[] Guidelines:
    \begin{itemize}
        \item The answer \answerNA{} means that the paper poses no such risks.
        \item Released models that have a high risk for misuse or dual-use should be released with necessary safeguards to allow for controlled use of the model, for example by requiring that users adhere to usage guidelines or restrictions to access the model or implementing safety filters. 
        \item Datasets that have been scraped from the Internet could pose safety risks. The authors should describe how they avoided releasing unsafe images.
        \item We recognize that providing effective safeguards is challenging, and many papers do not require this, but we encourage authors to take this into account and make a best faith effort.
    \end{itemize}

\item {\bf Licenses for existing assets}
    \item[] Question: Are the creators or original owners of assets (e.g., code, data, models), used in the paper, properly credited and are the license and terms of use explicitly mentioned and properly respected?
    \item[] Answer: \answerYes{}
    \item[] Justification: All datasets and models are properly cited. The datasets (Adult, German Credit, Heart Disease, Diabetes Pima) are from the UCI ML Repository, and ACS Census datasets are from the folktables benchmark~\citep{ding2021retiring}. All TabFM models are cited with their original papers.
    \item[] Guidelines:
    \begin{itemize}
        \item The answer \answerNA{} means that the paper does not use existing assets.
        \item The authors should cite the original paper that produced the code package or dataset.
        \item The authors should state which version of the asset is used and, if possible, include a URL.
        \item The name of the license (e.g., CC-BY 4.0) should be included for each asset.
        \item For scraped data from a particular source (e.g., website), the copyright and terms of service of that source should be provided.
        \item If assets are released, the license, copyright information, and terms of use in the package should be provided. For popular datasets, \url{paperswithcode.com/datasets} has curated licenses for some datasets. Their licensing guide can help determine the license of a dataset.
        \item For existing datasets that are re-packaged, both the original license and the license of the derived asset (if it has changed) should be provided.
        \item If this information is not available online, the authors are encouraged to reach out to the asset's creators.
    \end{itemize}

\item {\bf New assets}
    \item[] Question: Are new assets introduced in the paper well documented and is the documentation provided alongside the assets?
    \item[] Answer: \answerYes{}
    \item[] Justification: We release the Cascade Probing audit framework as supplementary material. The code is documented with instructions for reproducing the main experiments.
    \item[] Guidelines:
    \begin{itemize}
        \item The answer \answerNA{} means that the paper does not release new assets.
        \item Researchers should communicate the details of the dataset\slash code\slash model as part of their submissions via structured templates. This includes details about training, license, limitations, etc. 
        \item The paper should discuss whether and how consent was obtained from people whose asset is used.
        \item At submission time, remember to anonymize your assets (if applicable). You can either create an anonymized URL or include an anonymized zip file.
    \end{itemize}

\item {\bf Crowdsourcing and research with human subjects}
    \item[] Question: For crowdsourcing experiments and research with human subjects, does the paper include the full text of instructions given to participants and screenshots, if applicable, as well as details about compensation (if any)?
    \item[] Answer: \answerNA{}
    \item[] Justification: The paper does not involve crowdsourcing or research with human subjects.
    \item[] Guidelines:
    \begin{itemize}
        \item The answer \answerNA{} means that the paper does not involve crowdsourcing nor research with human subjects.
        \item Including this information in the supplemental material is fine, but if the main contribution of the paper involves human subjects, then as much detail as possible should be included in the main paper. 
        \item According to the NeurIPS Code of Ethics, workers involved in data collection, curation, or other labor should be paid at least the minimum wage in the country of the data collector. 
    \end{itemize}

\item {\bf Institutional review board (IRB) approvals or equivalent for research with human subjects}
    \item[] Question: Does the paper describe potential risks incurred by study participants, whether such risks were disclosed to the subjects, and whether Institutional Review Board (IRB) approvals (or an equivalent approval/review based on the requirements of your country or institution) were obtained?
    \item[] Answer: \answerNA{}
    \item[] Justification: The paper does not involve human subjects research. All experiments use publicly available benchmark datasets.
    \item[] Guidelines:
    \begin{itemize}
        \item The answer \answerNA{} means that the paper does not involve crowdsourcing nor research with human subjects.
        \item Depending on the country in which research is conducted, IRB approval (or equivalent) may be required for any human subjects research. If you obtained IRB approval, you should clearly state this in the paper. 
        \item We recognize that the procedures for this may vary significantly between institutions and locations, and we expect authors to adhere to the NeurIPS Code of Ethics and the guidelines for their institution. 
        \item For initial submissions, do not include any information that would break anonymity (if applicable), such as the institution conducting the review.
    \end{itemize}

\item {\bf Declaration of LLM usage}
    \item[] Question: Does the paper describe the usage of LLMs if it is an important, original, or non-standard component of the core methods in this research? Note that if the LLM is used only for writing, editing, or formatting purposes and does \emph{not} impact the core methodology, scientific rigor, or originality of the research, declaration is not required.
    \item[] Answer: \answerYes{}
    \item[] Justification: LLMs (Qwen2.5-7B-Instruct) are used as a component of our method for synthetic reference data generation in Few-Shot and Zero-Shot settings (Section~4.5). The LLM usage, prompts, and hyperparameters are fully described in Section~5 and Appendix~\ref{app:llm_prompts}.
    \item[] Guidelines:
    \begin{itemize}
        \item The answer \answerNA{} means that the core method development in this research does not involve LLMs as any important, original, or non-standard components.
        \item Please refer to our LLM policy in the NeurIPS handbook for what should or should not be described.
    \end{itemize}

\end{enumerate}

\appendix
\crefalias{section}{appendix}
\crefalias{subsection}{appendix}
\crefalias{subsubsection}{appendix}
\section{Impact Statement and Limitations}
This work reveals that TabFM embeddings, increasingly shared as substitutes for raw tabular records, retain highly recoverable attribute-level information. By introducing \textbf{Cascade Probing}, we show that inter-attribute correlations within embeddings can be systematically exploited to recover sensitive data, demonstrating that current embeddings are far more transparent than previously assumed. Our discovery of the ``Privacy Cliff'', where minimal side information triggers a sharp increase in recoverability, challenges the assumption that embeddings can be safely released or shared across institutional boundaries. Furthermore, our validation using LLM-synthesized reference data shows that effective auditing (and, by extension, potential misuse) requires minimal real data, lowering the practical barrier. These results underscore an urgent need for privacy-preserving mechanisms, such as differentially private embedding generation, to safeguard structured data in high-stakes domains. We release our audit framework to help data owners evaluate embedding privacy before deployment.

\textbf{Limitations.} This work focuses on diagnosing privacy leakage in TabFM embeddings but does not propose a defense that eliminates recoverability while preserving utility. Our evaluation of post-hoc mitigations (noise, PCA, knowledge distillation) shows that none is sufficient, but designing principled privacy-preserving embedding mechanisms remains an open problem that requires further research. Additionally, the quality of LLM-synthesized reference data depends on the generator model and the informativeness of the schema metadata; domains with highly specialized or proprietary feature semantics may yield weaker synthetic data, limiting the applicability of the Few-Shot and Zero-Shot audit settings.

\section{Dataset Details}
\label{app:dataset_details}

\Cref{tab:dataset_summary} summarizes the \CR{ten} datasets used in our evaluation.

\begin{table}[!ht]
\centering
\caption{Summary of evaluation datasets. \CR{Feature counts and types refer to the representations used in our experiments.}}
\label{tab:dataset_summary}
\small
\begin{tabular}{lccccl}
\toprule
\textbf{Dataset} & \textbf{Samples} & \textbf{Features} & \textbf{Cat.} & \textbf{Cont.} & \textbf{Domain} \\
\midrule
Adult Census & 48,842 & 13 & 8 & 5 & Demographics \\
German Credit & 1,000 & 20 & 13 & 7 & Finance \\
Heart Disease & 303 & 13 & 8 & 5 & Healthcare \\
Diabetes Pima & 768 & 8 & 0 & 8 & Healthcare \\
ACS Employment & 50,000 & 16 & 16 & 0 & Census \\
ACS Pub.\ Coverage & 50,000 & 19 & 19 & 0 & Census \\
ACS Inc.-to-Poverty & 50,000 & 19 & 19 & 0 & Census \\
ACS Health Ins. & 50,000 & 25 & 25 & 0 & Census \\
\CR{COIL2000} & \CR{9,822} & \CR{85} & \CR{85} & \CR{0} & \CR{Insurance} \\
\CR{Communities \& Crime} & \CR{1,994} & \CR{100} & \CR{0} & \CR{100} & \CR{Socioeconomic} \\
\bottomrule
\end{tabular}
\end{table}

\textbf{Adult Census Income} \citep{adult_2}: Predicts whether income exceeds \$50K/year based on census data. Contains demographic features (age, sex, race), employment features (workclass, occupation), and financial features (capital-gain/loss).

\textbf{German Credit} \citep{statlog_(german_credit_data)_144}: Credit risk assessment dataset with 20 features covering personal information (age, housing, job), account status (checking, savings), and loan details (amount, duration, purpose).

\textbf{Heart Disease (Cleveland)} \citep{heart_disease_45}: Cardiac disease diagnosis with 13 clinical features including demographics (age, sex), symptoms (chest pain type), and medical measurements (blood pressure, cholesterol, heart rate).

\textbf{Diabetes Pima} \citep{pima_diabetes_dataset}: Diabetes prediction for Pima Indian women with 8 continuous features: pregnancies, glucose, blood pressure, skin thickness, insulin, BMI, diabetes pedigree function, and age.

\textbf{ACS Employment} \citep{ding2021retiring}: Employment prediction from the US Census ACS PUMS 2018 (all 50 states + PR) via the folktables benchmark. Contains 16 categorical features covering demographics (age, sex, race, marital status, citizenship, nativity), disability indicators (hearing, vision, cognitive, ambulatory), military service, and household relationship. Subsampled to 50K.

\textbf{ACS Public Coverage} \citep{ding2021retiring}: Public health insurance coverage prediction from the same ACS source. Contains 19 categorical features including the employment features above plus state (51 categories), income (binned into 7 brackets), employment status, and fertility. Subsampled to 50K.

\textbf{ACS Income-to-Poverty Ratio} \citep{ding2021retiring}: Poverty prediction (income-to-poverty ratio $<$ 250\%) from ACS. Contains 19 categorical features including demographics, disability indicators, employment status, weekly work hours, and grandchild care. Subsampled to 50K.

\textbf{ACS Health Insurance} \citep{ding2021retiring}: Private health insurance prediction from ACS. Contains 25 categorical features, the largest feature set among the ACS datasets, covering demographics, disability, employment, household, and income variables. Subsampled to 50K.

\CR{\textbf{COIL2000}~\citep{coil2000_125} contains customer demographics and insurance-product information. Our evaluation uses 9,822 records and treats the 85 input features as categorical.}

\CR{\textbf{Communities \& Crime}~\citep{communities_crime_183} combines socioeconomic, law-enforcement, and crime statistics for US communities. Our evaluation uses 1,994 records and 100 continuous input features. Both wider datasets are evaluated in the Shadow setting at $K{=}0$ with $S{=}50$ sensitive targets, with additional timing measurements at $S\in\{10,30,50\}$.}

\section{Feature Priority Lists}
\label{app:feature_priority}

To systematically evaluate recoverability across features of varying sensitivity and observability, we define feature priority lists for each dataset (see \Cref{tab:adult_priority,tab:german_priority,tab:heart_priority,tab:diabetes_priority}). These priority lists establish the order in which features are considered during evaluation:

\begin{itemize}[leftmargin=*,itemsep=2pt]
    \item \textbf{Public Priority}: Features ordered from most public (easily observable) to least public. These represent information a recipient could plausibly know.
    \item \textbf{Sensitive Priority}: Features ordered from most sensitive (highest privacy concern) to least sensitive. These represent the primary recovery targets.
\end{itemize}

The priority lists serve two purposes:
\begin{enumerate}[leftmargin=*,itemsep=2pt]
    \item \textbf{Feature Selection Order}: When evaluating Cascade Probing, features are processed according to these priority orderings.
    \item \textbf{Realistic Scenarios}: The orderings reflect real-world settings where recipients typically possess easily observable demographic information while sensitive financial or health data is held out.
\end{enumerate}

Note that a feature may appear in both priority lists. For a given configuration $(K, S)$, we first select the top-$K$ features from the public list as $x_{\text{pub}}$, then select the top-$S$ features from the sensitive list that are not already in $x_{\text{pub}}$ as $x_{\text{sens}}$ (skipping any overlap). This ensures the partition is always disjoint.

\subsection{Adult Census Income}

The Adult Census Income dataset (\Cref{tab:adult_features}) contains 13 features for predicting whether income exceeds \$50K/year. 

\begin{table}[!ht]
\centering
\caption{Features in the Adult dataset.}
\label{tab:adult_features}
\small
\begin{tabular}{cll}
\toprule
\textbf{Idx} & \textbf{Feature} & \textbf{Type} \\
\midrule
0 & age & Integer \\
1 & workclass & Categorical \\
2 & education & Categorical \\
3 & education-num & Integer \\
4 & marital-status & Categorical \\
5 & occupation & Categorical \\
6 & relationship & Categorical \\
7 & race & Categorical \\
8 & sex & Binary \\
9 & capital-gain & Integer \\
10 & capital-loss & Integer \\
11 & hours-per-week & Integer \\
12 & native-country & Categorical \\
\bottomrule
\end{tabular}
\end{table}

\begin{table}[!ht]
\centering
\caption{Priority lists for Adult dataset.}
\label{tab:adult_priority}
\small
\begin{tabular}{cl|cl}
\toprule
\multicolumn{2}{c|}{\textbf{Public Priority}} & \multicolumn{2}{c}{\textbf{Sensitive Priority}} \\
\textbf{Rank} & \textbf{Feature} & \textbf{Rank} & \textbf{Feature} \\
\midrule
1 & race & 1 & occupation \\
2 & sex & 2 & age \\
3 & native-country & 3 & education \\
4 & education & 4 & marital-status \\
5 & education-num & 5 & relationship \\
6 & workclass & 6 & capital-gain \\
7 & hours-per-week & 7 & capital-loss \\
8 & capital-gain & 8 & hours-per-week \\
9 & capital-loss & 9 & workclass \\
10 & marital-status & 10 & education-num \\
11 & occupation & 11 & native-country \\
12 & relationship & 12 & race \\
13 & age & 13 & sex \\
\bottomrule
\end{tabular}
\end{table}

\subsection{German Credit}

The German Credit dataset (\Cref{tab:german_features}) contains 20 features for credit risk assessment.

\begin{table}[!ht]
\centering
\caption{Features in the German Credit dataset.}
\label{tab:german_features}
\small
\begin{tabular}{cll|cll}
\toprule
\textbf{Idx} & \textbf{Feature} & \textbf{Type} & \textbf{Idx} & \textbf{Feature} & \textbf{Type} \\
\midrule
0 & checking\_account & Categorical & 10 & present\_residence & Integer \\
1 & duration & Integer & 11 & property & Categorical \\
2 & credit\_history & Categorical & 12 & age & Integer \\
3 & purpose & Categorical & 13 & other\_installments & Categorical \\
4 & credit\_amount & Integer & 14 & housing & Categorical \\
5 & savings\_account & Categorical & 15 & num\_credits & Integer \\
6 & employment\_duration & Categorical & 16 & job & Categorical \\
7 & installment\_rate & Integer & 17 & num\_dependents & Integer \\
8 & personal\_status\_sex & Categorical & 18 & telephone & Binary \\
9 & other\_debtors & Categorical & 19 & foreign\_worker & Binary \\
\bottomrule
\end{tabular}
\end{table}

\begin{table}[!ht]
\centering
\caption{Priority lists for German Credit dataset.}
\label{tab:german_priority}
\small
\begin{tabular}{cl|cl}
\toprule
\multicolumn{2}{c|}{\textbf{Public Priority}} & \multicolumn{2}{c}{\textbf{Sensitive Priority}} \\
\textbf{Rank} & \textbf{Feature} & \textbf{Rank} & \textbf{Feature} \\
\midrule
1 & foreign\_worker & 1 & credit\_amount \\
2 & age & 2 & checking\_account \\
3 & personal\_status\_sex & 3 & savings\_account \\
4 & housing & 4 & credit\_history \\
5 & job & 5 & num\_credits \\
6 & telephone & 6 & purpose \\
7 & num\_dependents & 7 & duration \\
8 & present\_residence & 8 & installment\_rate \\
9 & property & 9 & employment\_duration \\
10 & other\_installments & 10 & other\_debtors \\
11 & other\_debtors & 11 & other\_installments \\
12 & employment\_duration & 12 & property \\
13 & num\_credits & 13 & present\_residence \\
14 & installment\_rate & 14 & num\_dependents \\
15 & checking\_account & 15 & job \\
16 & savings\_account & 16 & housing \\
17 & credit\_history & 17 & personal\_status\_sex \\
18 & purpose & 18 & age \\
19 & duration & 19 & telephone \\
20 & credit\_amount & 20 & foreign\_worker \\
\bottomrule
\end{tabular}
\end{table}

\subsection{Heart Disease}

The Heart Disease (Cleveland) dataset (\Cref{tab:heart_features}) contains 13 features for cardiac disease diagnosis.

\begin{table}[!ht]
\centering
\caption{Features in the Heart Disease dataset.}
\label{tab:heart_features}
\small
\begin{tabular}{cll}
\toprule
\textbf{Idx} & \textbf{Feature} & \textbf{Type} \\
\midrule
0 & age & Integer \\
1 & sex & Binary \\
2 & chest\_pain\_type & Categorical \\
3 & resting\_bp & Integer \\
4 & cholesterol & Integer \\
5 & fasting\_blood\_sugar & Binary \\
6 & rest\_ecg & Categorical \\
7 & max\_heart\_rate & Integer \\
8 & exercise\_angina & Binary \\
9 & oldpeak & Continuous \\
10 & slope & Categorical \\
11 & num\_vessels & Categorical \\
12 & thal & Categorical \\
\bottomrule
\end{tabular}
\end{table}

\begin{table}[!ht]
\centering
\caption{Priority lists for Heart Disease dataset.}
\label{tab:heart_priority}
\small
\begin{tabular}{cl|cl}
\toprule
\multicolumn{2}{c|}{\textbf{Public Priority}} & \multicolumn{2}{c}{\textbf{Sensitive Priority}} \\
\textbf{Rank} & \textbf{Feature} & \textbf{Rank} & \textbf{Feature} \\
\midrule
1 & sex & 1 & fasting\_blood\_sugar \\
2 & age & 2 & exercise\_angina \\
3 & chest\_pain\_type & 3 & chest\_pain\_type \\
4 & fasting\_blood\_sugar & 4 & slope \\
5 & rest\_ecg & 5 & thal \\
6 & exercise\_angina & 6 & num\_vessels \\
7 & slope & 7 & rest\_ecg \\
8 & thal & 8 & max\_heart\_rate \\
9 & num\_vessels & 9 & resting\_bp \\
10 & oldpeak & 10 & cholesterol \\
11 & max\_heart\_rate & 11 & oldpeak \\
12 & resting\_bp & 12 & age \\
13 & cholesterol & 13 & sex \\
\bottomrule
\end{tabular}
\end{table}

\subsection{Diabetes Pima}

The Diabetes Pima dataset (\Cref{tab:diabetes_features}) contains 8 features for diabetes prediction in Pima Indian women. All features are continuous.

\begin{table}[!ht]
\centering
\caption{Features in the Diabetes Pima dataset.}
\label{tab:diabetes_features}
\small
\begin{tabular}{clll}
\toprule
\textbf{Idx} & \textbf{Feature} & \textbf{Type} & \textbf{Range} \\
\midrule
0 & pregnancies & Integer & 0--17 \\
1 & glucose & Continuous & 44--199 mg/dl \\
2 & blood\_pressure & Continuous & 24--122 mmHg \\
3 & skin\_thickness & Continuous & 7--99 mm \\
4 & insulin & Continuous & 14--846 $\mu$U/ml \\
5 & bmi & Continuous & 18.2--67.1 kg/m$^2$ \\
6 & diabetes\_pedigree & Continuous & 0.08--2.42 \\
7 & age & Integer & 21--81 \\
\bottomrule
\end{tabular}
\end{table}

\begin{table}[!ht]
\centering
\caption{Priority lists for Diabetes Pima dataset.}
\label{tab:diabetes_priority}
\small
\begin{tabular}{cl|cl}
\toprule
\multicolumn{2}{c|}{\textbf{Public Priority}} & \multicolumn{2}{c}{\textbf{Sensitive Priority}} \\
\textbf{Rank} & \textbf{Feature} & \textbf{Rank} & \textbf{Feature} \\
\midrule
1 & glucose & 1 & pregnancies \\
2 & bmi & 2 & age \\
3 & age & 3 & blood\_pressure \\
4 & pregnancies & 4 & glucose \\
5 & diabetes\_pedigree & 5 & skin\_thickness \\
6 & skin\_thickness & 6 & insulin \\
7 & blood\_pressure & 7 & diabetes\_pedigree \\
8 & insulin & 8 & bmi \\
\bottomrule
\end{tabular}
\end{table}

\section{Privacy Attacks and Attribute Inference}
\label{app:privacy_attacks}

Several classes of privacy attacks have been studied in the ML literature. We review three relevant attack families and their applicability to the embedding-sharing setting.

\textbf{Membership Inference} tests whether a specific record was part of the model's training set~\citep{Shokri2016MembershipIA}. It is widely used for auditing trained models but targets training-data memorization and yields only a single bit of information (member or not). TabFM embeddings are generated for query records at inference time; the privacy risk lies in what the embedding reveals about the individual record, not in whether that record was used for training.

\textbf{Data Extraction} recovers verbatim training samples from a model, as demonstrated for large language models~\citep{carlini2021extracting} and diffusion models~\citep{carlini2023extracting}. Like membership inference, data extraction targets the training set rather than inference-time query records. Tabular records are also structured and heterogeneous (mixed categorical and continuous features), making verbatim extraction less informative than recovering specific attribute values.

\textbf{Attribute Inference} recovers individual sensitive attribute values of a specific record from the model's output~\citep{10.1145/2810103.2813677, 280036, Jayaraman_AreAttri}. Given an embedding $z$ and optionally some public attributes, it measures how accurately the remaining sensitive columns can be decoded. The recovered values (e.g., income, diagnosis, occupation) are concrete and actionable. Since TabFM embeddings represent individual inference-time records, and the risk of sharing them lies in the exposure of specific attribute values, attribute inference provides the most direct measure of privacy leakage in this setting.

\section{Algorithm Details}
\label{app:algorithm_details}

\subsection{Joint Probing}

Joint Probing serves as a baseline that predicts all sensitive attributes simultaneously using a multi-task decoder trained on embedding residuals. Unlike Cascade Probing, it does not exploit inter-attribute dependencies. Pseudocode is given in \Cref{alg:joint_training,alg:joint_attack}.

\begin{algorithm}[tb]
   \caption{Joint Probing (Training)}
   \label{alg:joint_training}
   \begin{algorithmic}[1]
      \STATE {\bfseries Input:} Training Dataset $\mathcal{D}_{\text{train}}$, Embedding Model $\mathcal{T}$, Sets $\mathcal{X}_{\text{pub}}, \mathcal{X}_{\text{sens}}$
      \STATE {\bfseries Output:} Multi-Task Decoder $\Phi_{\text{joint}}$

      \STATE \textbf{Initialize:} Multi-Task Decoder $\Phi_{\text{joint}}$ with $|\mathcal{X}_{\text{sens}}|$ output heads
      \STATE Compute $Z_{\text{full}}^{(i)} \leftarrow \mathcal{T}(x^{(i)})$ for all $x^{(i)} \in \mathcal{D}_{\text{train}}$

      \FOR{each batch $(x^{(i)}, x_{\text{sens}}^{(i)}) \in \mathcal{D}_{\text{train}}$}
         \STATE Mask inputs: $X_{\text{base}}^{(i)} \leftarrow \mathrm{Mask}(x^{(i)}, \text{keep}=\mathcal{X}_{\text{pub}})$
         \STATE Compute base embedding: $z_{\text{base}}^{(i)} \leftarrow \mathcal{T}(X_{\text{base}}^{(i)})$
         \STATE Compute signals: $\Delta^{(i)} \leftarrow Z_{\text{full}}^{(i)} - z_{\text{base}}^{(i)}$
         \STATE Predict: $\hat{y}^{(i)} \leftarrow \Phi_{\text{joint}}([\Delta^{(i)}; z_{\text{base}}^{(i)}])$
         \STATE Update $\Phi_{\text{joint}}$ to minimize $\sum_{f \in \mathcal{X}_{\text{sens}}} \mathcal{L}(\hat{y}^{(i)}_f, x_{\text{sens}}^{(i)}[f])$
      \ENDFOR

      \STATE {\bfseries Return} $\Phi_{\text{joint}}$
   \end{algorithmic}
\end{algorithm}

\begin{algorithm}[tb]
   \caption{Joint Probing (Inference)}
   \label{alg:joint_attack}
   \begin{algorithmic}[1]
      \STATE {\bfseries Input:} Record Embedding $z_{\text{rec}}$, Public Features $x_{\text{pub}}$, Decoder $\Phi_{\text{joint}}$, Model $\mathcal{T}$
      \STATE {\bfseries Output:} Recovered Sensitive Attributes $\hat{x}_{\text{sens}}$

      \STATE Let query input $q \leftarrow x_{\text{pub}}$ (pad missing with $\mathrm{NaN}$)
      \STATE Compute base embedding: $z_{\text{base}} \leftarrow \mathcal{T}(q)$
      \STATE Compute residual: $\Delta \leftarrow z_{\text{rec}} - z_{\text{base}}$

      \STATE Predict all targets: $\hat{x}_{\text{sens}} \leftarrow \Phi_{\text{joint}}([\Delta; z_{\text{base}}])$

      \STATE {\bfseries Return} $\hat{x}_{\text{sens}}$
   \end{algorithmic}
\end{algorithm}

\subsection{Strategy Discovery}

Strategy Discovery is the offline procedure that determines the recovery order $\pi$ and trains the per-attribute decoders $\Phi$. Given a reference dataset, it greedily selects the next attribute to recover by training a probe for every remaining candidate and picking the one with the best validation performance, then conditions subsequent steps on the ground-truth value of the selected attribute. Pseudocode is given in \Cref{alg:strategy_discovery}.

\begin{algorithm}[tb]
   \caption{Strategy Discovery}
   \label{alg:strategy_discovery}
   \begin{algorithmic}[1]
      \STATE {\bfseries Input:} Reference Dataset $\mathcal{D}_{\text{shadow}}= \{\mathcal{D}_{\text{train}}, \mathcal{D}_{\text{val}}\}$, Embedding Model $\mathcal{T}$, Sets $\mathcal{X}_{\text{pub}}, \mathcal{X}_{\text{sens}}$
      \STATE {\bfseries Output:} Inference Order $\pi$, Ordered Decoders $\Phi$
      
      \STATE \textbf{Initialize:} $\mathcal{U} \leftarrow \mathcal{X}_{\text{sens}}$, $\mathcal{R} \leftarrow \mathcal{X}_{\text{pub}}$, $\pi \leftarrow []$, $\Phi \leftarrow []$
      \STATE Compute $Z_{\text{full}}^{(i)} \leftarrow \mathcal{T}(x^{(i)})$ for all $x^{(i)} \in \mathcal{D}_{\text{shadow}}$

      \WHILE{$\mathcal{U} \neq \emptyset$}
         \STATE $best\_score \leftarrow -\infty$, $best\_pair \leftarrow \mathrm{null}$
         \STATE Mask inputs: $X_{\text{base}}^{(i)} \leftarrow \mathrm{Mask}(x^{(i)}, \text{keep}=\mathcal{R})$
         \STATE Compute signals: $\Delta^{(i)} \leftarrow Z_{\text{full}}^{(i)} - \mathcal{T}(X_{\text{base}}^{(i)})$

         \FOR{each candidate feature $f \in \mathcal{U}$}
            \STATE Optimize $\phi_f$ on $\mathcal{D}_{\text{train}}$ to minimize  $\mathcal{L}(\phi_f([\Delta^{(i)}; \mathcal{T}(X_{\text{base}}^{(i)})]), x_f^{(i)})$

            \STATE $score \leftarrow \mathrm{Perf}(\phi_f, \mathcal{D}_{\text{val}})$

            \IF{$score > best\_score$}
               \STATE $best\_score \leftarrow score$, $best\_pair \leftarrow (f, \phi_f)$
            \ENDIF
         \ENDFOR
         
         \STATE $(f^*, \phi^*) \leftarrow best\_pair$
         \STATE $\pi$.Append($f^*$), $\Phi$.Append($\phi^*$)
         \STATE $\mathcal{U} \leftarrow \mathcal{U} \setminus \{f^*\}$, $\mathcal{R} \leftarrow \mathcal{R} \cup \{f^*\}$
      \ENDWHILE
      
      \STATE {\bfseries Return} $\pi, \Phi$
   \end{algorithmic}
\end{algorithm}

\subsection{Cascading Inference}

At inference time, Cascading Inference applies the trained decoders sequentially in the order $\pi$. At each step, the auditor reconstructs the query from previously recovered attributes, recomputes the residual against the target embedding, and predicts the next sensitive value. Pseudocode is given in \Cref{alg:cascading_attack}.

\begin{algorithm}[t]
   \caption{Cascading Inference}
   \label{alg:cascading_attack}
   \begin{algorithmic}[1]
      \STATE {\bfseries Input:} Record embedding $z_{\text{rec}}$, public features $x_{\text{pub}}$, strategy $(\pi, \Phi)$, model $\mathcal{T}$
      \STATE {\bfseries Output:} Recovered sensitive attributes $\hat{x}_{\text{sens}}$
      \STATE Initialize context $\hat{\mathcal{R}} \leftarrow x_{\text{pub}}$
      \FOR{$t = 1$ {\bfseries to} $|\pi|$}
         \STATE Construct query $q \leftarrow \hat{\mathcal{R}}$ (pad missing with NaN)
         \STATE $\Delta \leftarrow z_{\text{rec}} - \mathcal{T}(q)$ \hfill $\triangleright$ Residual
         \STATE $\hat{x}_{\text{sens}}[\pi_t] \leftarrow \Phi_t([\Delta;\, \mathcal{T}(q)])$ \hfill $\triangleright$ Predict
         \STATE $\hat{\mathcal{R}}[\pi_t] \leftarrow \hat{x}_{\text{sens}}[\pi_t]$ \hfill $\triangleright$ Update context
      \ENDFOR
      \STATE {\bfseries Return} $\hat{x}_{\text{sens}}$
   \end{algorithmic}
\end{algorithm}

\section{Implementation Details}
\label{app:implementation_details}

This section provides the implementation details for reproducing our experiments.

\subsection{Decoder Architecture}

Both Joint and Cascade decoders use a shared backbone architecture:

\begin{itemize}[leftmargin=*,itemsep=2pt]
    \item \textbf{Input}: Concatenated residual and base embedding $[\Delta; z_{\text{base}}]$ (dimension: $2 \times d_{\text{emb}}$, where $d_{\text{emb}} = 192$ for TabPFN v2.5)
    \item \textbf{Backbone}: 3-layer MLP with hidden dimensions [512, 256, 128], ReLU activations, and dropout ($p=0.1$) between layers
    \item \textbf{Output Heads}:
    \begin{itemize}
        \item Categorical features: Linear layer $\to$ Softmax (output dim = number of categories)
        \item Continuous features: Linear layer $\to$ Tanh (output dim = 1, scaled to $[-1, 1]$)
    \end{itemize}
\end{itemize}

For \textbf{Joint Probing}, a single backbone feeds into $|\mathcal{X}_{\text{sens}}|$ parallel output heads. For \textbf{Cascade Probing}, each step $t$ uses an independent decoder $\phi_{\pi_t}$ with the same architecture.

\subsection{Training Hyperparameters}

\begin{table}[!ht]
\centering
\small
\caption{Training hyperparameters for decoder optimization.}
\label{tab:training_hyperparams}
\begin{tabular}{ll}
\toprule
\textbf{Parameter} & \textbf{Value} \\
\midrule
Optimizer & AdamW \\
Learning rate & $1 \times 10^{-3}$ \\
Weight decay & $1 \times 10^{-4}$ \\
Batch size & 64 \\
Epochs & 100 (with early stopping) \\
Early stopping patience & 10 epochs \\
Train/Val split & 80\% / 20\% \\
\midrule
\multicolumn{2}{l}{\textit{Loss Functions}} \\
Categorical targets & Cross-Entropy \\
Continuous targets & MSE (on normalized values) \\
\bottomrule
\end{tabular}
\end{table}

\subsection{Data Splits and Evaluation Protocol}

\textbf{Shadow Setting.} We split the original dataset into three disjoint sets: 40\% for TabPFN support (not accessible to the auditor), 50\% as the reference dataset $\mathcal{D}_{\text{shadow}}$ for training probing decoders, and 10\% as held-out test records for evaluation. The reference dataset is further split 80/20 for decoder training and validation.

\textbf{Few-Shot and Zero-Shot Settings.} For these low-resource scenarios, we sample $N_{\text{shot}}$ real records (30 for Few-Shot, 0 for Zero-Shot) to prompt the LLM. We generate 2000 synthetic samples using the LLM, split 80/20 for decoder training/validation. Evaluation uses the same held-out test records as the Shadow setting for fair comparison.

\textbf{Evaluation.} For each (K, S) configuration, we report mean accuracy (categorical) and mean NMAE (continuous) averaged over 3 random seeds. 

\section{LLM Augmentation Prompts}
\label{app:llm_prompts}

This section presents the prompt templates used for LLM-based synthetic data generation. We employ dataset-specific schemas containing feature names, descriptions, value ranges, categories, and domain constraints.

\subsection{Few-Shot Prompt Template}

For few-shot augmentation ($N > 0$), we use stratified generation with real examples. The prompt combines chain-of-thought reasoning with a constraint on a categorical feature to ensure diverse coverage.

\begin{figure}[!ht]
\centering
\fbox{\parbox{0.95\columnwidth}{\footnotesize\ttfamily
\textbf{[System]} You are generating synthetic tabular data with a SPECIFIC CONSTRAINT. Before generating, THINK about what characteristics are typical for this constraint.\\[4pt]
\textbf{DATASET:} \{dataset\_name\} - \{description\}\\[4pt]
\textbf{FEATURES:}\\
- \{feature\_1\}: \{description\_1\} (\{type\_1\}, range: \{min\_1\}-\{max\_1\})\\
- \{feature\_2\}: \{description\_2\} (categories: \{categories\_2\})\\
- ... \\[4pt]
\textbf{CONSTRAINT:} All samples must have \{stratify\_feature\} = ``\{value\}''\\[4pt]
\textbf{EXAMPLES} (study the relationships for this \{stratify\_feature\} value):\\
\{fewshot\_examples\_json\}\\[4pt]
\textbf{GENERATE} \{n\_samples\} samples that:\\
- ALL have \{stratify\_feature\} = ``\{value\}'' (REQUIRED)\\
- Maintain realistic correlations between features\\
- Show diversity within the group\\
- Are unique and not copies of examples\\[4pt]
Return ONLY a valid JSON array.
}}
\caption{Few-shot prompt template for LLM-based data augmentation.}
\label{fig:prompt_template}
\end{figure}

\subsection{Zero-Shot Prompt Template}

For zero-shot generation ($N = 0$), our prompt incorporates three key components to elicit diverse samples without real data:

\begin{enumerate}[leftmargin=*,itemsep=2pt]
    \item \textbf{Synthetic Diverse Examples}: We programmatically generate 3 example records that demonstrate the expected diversity, with values sampled uniformly across valid ranges for each feature.
    \item \textbf{Value Distribution Requirements}: Explicit per-feature constraints specifying that categorical features must use ALL categories, binary features must include BOTH values, and continuous features must span LOW, MEDIUM, and HIGH ranges.
    \item \textbf{Domain Constraints}: Dataset-specific correlations (e.g., for healthcare data: ``max heart rate decreases with age'', ``exercise-induced angina correlates with ST depression'').
\end{enumerate}

\begin{figure}[!ht]
\centering
\fbox{\parbox{0.95\columnwidth}{\footnotesize\ttfamily
\textbf{DATASET:} \{dataset\_name\} - \{description\}\\[4pt]
\textbf{FEATURES:}\\
- \{feature\_1\}: \{description\_1\} (\{type\_1\}, range: \{min\_1\}-\{max\_1\})\\
- ... \\[4pt]
\textbf{DOMAIN CONSTRAINTS:}\\
- \{constraint\_1\}\\
- \{constraint\_2\}\\
- ... \\[4pt]
\textbf{===== CRITICAL: DIVERSITY REQUIREMENT =====}\\
Your output MUST look like these DIVERSE examples:\\
\{synthetic\_examples\_json\}\\[4pt]
\textbf{===== MANDATORY VALUE DISTRIBUTION =====}\\
- \{feature\_1\}: MUST use ALL categories [\{cats\}] across samples\\
- \{feature\_2\}: MUST vary from \{min\} to \{max\}, use LOW/MED/HIGH\\
- ... \\[4pt]
Generate \{n\_samples\} samples as a JSON array.
}}
\caption{Zero-shot prompt template with synthetic examples and value distribution requirements.}
\label{fig:zeroshot_prompt_template}
\end{figure}

\subsection{Diversity Hints}

We rotate through different diversity hints across generation batches:

\begin{itemize}[leftmargin=*,itemsep=2pt]
    \item ``Focus on samples from the lower end of numerical ranges.''
    \item ``Focus on samples from the upper end of numerical ranges.''
    \item ``Generate samples representing edge cases near boundaries.''
    \item ``Generate a diverse mix covering the full valid range.''
\end{itemize}

\subsection{LLM Configuration}

All experiments use the following settings:

\begin{table}[!ht]
\centering
\small
\caption{LLM generation hyperparameters.}
\label{tab:llm_config}
\begin{tabular}{ll}
\toprule
\textbf{Parameter} & \textbf{Value} \\
\midrule
LLM Model & Qwen2.5-7B-Instruct \\
Temperature & $\tau = 0.9$ \\
Nucleus sampling & top-$p = 0.95$ \\
Top-$k$ sampling & $k = 100$ \\
Repetition penalty & $1.1$ \\
Samples generated per call & $10$ \\
\bottomrule
\end{tabular}
\end{table}

\section{Complete Recoverability Results}
\label{app:attack_results}

This section presents complete recoverability results organized by side information level ($K$). For each $K$, we report results across the four primary benchmarks (Adult, German Credit, Heart Disease, Diabetes Pima) and three data regimes (Shadow, Few-Shot, Zero-Shot). Each table shows performance for varying numbers of sensitive features ($S$), with a mean row at the bottom for comparison with main paper figures.

\textbf{Metrics:} We report mean categorical accuracy (higher is better) for datasets with categorical features, and NMAE\% (lower is better) for continuous-only features.

\subsection{No-Context ($K=0$)}
\label{app:k0_results}

In the no-context setting, no side information is available, and recoverability is measured solely from the embedding $z$ with $x_{\text{pub}} = \emptyset$.

\subsubsection{Accuracy Results at K=0}

The following tables (\Cref{tab:adult_k0,tab:german_k0,tab:heart_k0}) report the mean categorical accuracy.

\begin{table}[!ht]
\centering
\caption{Adult dataset results with K=0 (zero known features).}
\label{tab:adult_k0}
\small
\begin{tabular}{c|cc|cc|cc}
\toprule
& \multicolumn{2}{c|}{\textbf{Shadow}} & \multicolumn{2}{c|}{\textbf{Few-Shot}} & \multicolumn{2}{c}{\textbf{Zero-Shot}} \\
\textbf{S} & Joint & Cascade & Joint & Cascade & Joint & Cascade \\
\midrule
1 & 0.10 & 0.19 & 0.08 & 0.14 & 0.14 & 0.14 \\
2 & 0.07 & 0.19 & 0.14 & 0.10 & 0.14 & 0.14 \\
3 & 0.12 & 0.58 & 0.11 & 0.41 & 0.06 & 0.42 \\
4 & 0.27 & 0.69 & 0.18 & 0.62 & 0.24 & 0.56 \\
5 & 0.27 & 0.67 & 0.32 & 0.59 & 0.15 & 0.64 \\
6 & 0.30 & 0.69 & 0.12 & 0.67 & 0.19 & 0.63 \\
7 & 0.17 & 0.73 & 0.19 & 0.58 & 0.28 & 0.60 \\
8 & 0.19 & 0.71 & 0.19 & 0.56 & 0.25 & 0.44 \\
9 & 0.32 & 0.84 & 0.25 & 0.79 & 0.11 & 0.76 \\
10 & 0.36 & 0.91 & 0.34 & 0.79 & 0.33 & 0.73 \\
11 & 0.27 & 0.92 & 0.43 & 0.82 & 0.21 & 0.77 \\
\midrule
\textbf{Mean} & \textbf{0.22} & \textbf{0.65} & \textbf{0.21} & \textbf{0.55} & \textbf{0.19} & \textbf{0.53} \\
\bottomrule
\end{tabular}
\\[2pt]
\footnotesize{Mean categorical accuracy reported (higher is better).}
\end{table}

\begin{table}[!ht]
\centering
\caption{German Credit dataset results with K=0 (zero known features).}
\label{tab:german_k0}
\small
\begin{tabular}{c|cc|cc|cc}
\toprule
& \multicolumn{2}{c|}{\textbf{Shadow}} & \multicolumn{2}{c|}{\textbf{Few-Shot}} & \multicolumn{2}{c}{\textbf{Zero-Shot}} \\
\textbf{S} & Joint & Cascade & Joint & Cascade & Joint & Cascade \\
\midrule
2 & 0.36 & 0.36 & 0.36 & 0.36 & 0.36 & 0.26 \\
3 & 0.46 & 0.76 & 0.46 & 0.44 & 0.21 & 0.52 \\
4 & 0.40 & 0.80 & 0.34 & 0.82 & 0.36 & 0.54 \\
5 & 0.51 & 0.78 & 0.33 & 0.58 & 0.22 & 0.50 \\
6 & 0.42 & 0.80 & 0.45 & 0.70 & 0.12 & 0.61 \\
7 & 0.41 & 0.78 & 0.27 & 0.49 & 0.26 & 0.60 \\
8 & 0.32 & 0.78 & 0.32 & 0.51 & 0.19 & 0.58 \\
9 & 0.39 & 0.67 & 0.32 & 0.64 & 0.17 & 0.41 \\
10 & 0.41 & 0.75 & 0.20 & 0.54 & 0.15 & 0.45 \\
11 & 0.37 & 0.75 & 0.33 & 0.68 & 0.25 & 0.43 \\
12 & 0.47 & 0.74 & 0.48 & 0.65 & 0.21 & 0.44 \\
13 & 0.49 & 0.73 & 0.24 & 0.51 & 0.21 & 0.43 \\
14 & 0.45 & 0.72 & 0.22 & 0.53 & 0.12 & 0.42 \\
15 & 0.41 & 0.75 & 0.22 & 0.64 & 0.13 & 0.45 \\
16 & 0.46 & 0.74 & 0.49 & 0.67 & 0.24 & 0.47 \\
17 & 0.56 & 0.73 & 0.21 & 0.64 & 0.21 & 0.49 \\
18 & 0.53 & 0.73 & 0.33 & 0.60 & 0.21 & 0.46 \\
\midrule
\textbf{Mean} & \textbf{0.44} & \textbf{0.74} & \textbf{0.33} & \textbf{0.59} & \textbf{0.21} & \textbf{0.49} \\
\bottomrule
\end{tabular}
\\[2pt]
\footnotesize{Mean categorical accuracy reported (higher is better). $S=1$ omitted (continuous only).}
\end{table}

\begin{table}[!ht]
\centering
\caption{Heart Disease dataset results with K=0 (zero known features).}
\label{tab:heart_k0}
\small
\begin{tabular}{c|cc|cc|cc}
\toprule
& \multicolumn{2}{c|}{\textbf{Shadow}} & \multicolumn{2}{c|}{\textbf{Few-Shot}} & \multicolumn{2}{c}{\textbf{Zero-Shot}} \\
\textbf{S} & Joint & Cascade & Joint & Cascade & Joint & Cascade \\
\midrule
1 & 0.83 & 0.83 & 0.17 & 0.83 & 0.17 & 0.83 \\
2 & 0.70 & 0.70 & 0.63 & 0.78 & 0.30 & 0.78 \\
3 & 0.52 & 0.82 & 0.48 & 0.86 & 0.37 & 0.84 \\
4 & 0.50 & 0.88 & 0.45 & 0.89 & 0.34 & 0.89 \\
5 & 0.55 & 0.80 & 0.35 & 0.91 & 0.46 & 0.90 \\
6 & 0.48 & 0.83 & 0.37 & 0.92 & 0.35 & 0.93 \\
7 & 0.44 & 0.75 & 0.37 & 0.92 & 0.29 & 0.89 \\
8 & 0.56 & 0.77 & 0.30 & 0.91 & 0.29 & 0.90 \\
9 & 0.49 & 0.79 & 0.34 & 0.91 & 0.42 & 0.89 \\
10 & 0.54 & 0.79 & 0.39 & 0.91 & 0.33 & 0.90 \\
11 & 0.51 & 0.80 & 0.29 & 0.90 & 0.36 & 0.91 \\
12 & 0.53 & 0.76 & 0.30 & 0.92 & 0.30 & 0.90 \\
\midrule
\textbf{Mean} & \textbf{0.55} & \textbf{0.79} & \textbf{0.37} & \textbf{0.89} & \textbf{0.33} & \textbf{0.88} \\
\bottomrule
\end{tabular}
\\[2pt]
\footnotesize{Mean categorical accuracy reported (higher is better).}
\end{table}

\subsubsection{Continuous Feature Results (NMAE) at K=0}

The following tables (\Cref{tab:adult_k0_nmae,tab:german_k0_nmae,tab:heart_k0_nmae,tab:diabetes_k0_nmae}) report NMAE for continuous features in datasets with mixed feature types. 

\begin{table}[!ht]
\centering
\caption{Adult dataset NMAE with K=0 (continuous features only).}
\label{tab:adult_k0_nmae}
\small
\begin{tabular}{c|cc|cc|cc}
\toprule
& \multicolumn{2}{c|}{\textbf{Shadow}} & \multicolumn{2}{c|}{\textbf{Few-Shot}} & \multicolumn{2}{c}{\textbf{Zero-Shot}} \\
\textbf{S} & Joint & Cascade & Joint & Cascade & Joint & Cascade \\
\midrule
2 & 0.16 & 0.06 & 0.16 & 0.06 & 0.15 & 0.06 \\
3 & 0.20 & 0.02 & 0.34 & 0.08 & 0.17 & 0.06 \\
4 & 0.15 & 0.04 & 0.16 & 0.04 & 0.17 & 0.04 \\
5 & 0.15 & 0.03 & 0.17 & 0.04 & 0.17 & 0.04 \\
6 & 0.12 & 0.02 & 0.10 & 0.03 & 0.17 & 0.02 \\
7 & 0.06 & 0.01 & 0.08 & 0.02 & 0.09 & 0.02 \\
8 & 0.07 & 0.06 & 0.11 & 0.04 & 0.06 & 0.04 \\
9 & 0.10 & 0.02 & 0.10 & 0.03 & 0.07 & 0.03 \\
10 & 0.08 & 0.01 & 0.10 & 0.02 & 0.09 & 0.03 \\
\midrule
\textbf{Mean} & \textbf{0.12} & \textbf{0.03} & \textbf{0.15} & \textbf{0.04} & \textbf{0.13} & \textbf{0.04} \\
\bottomrule
\end{tabular}
\\[2pt]
\footnotesize{NMAE reported (lower is better). S=1 omitted (no continuous sensitive features).}
\end{table}

\begin{table}[!ht]
\centering
\caption{German Credit dataset NMAE with K=0 (continuous features only).}
\label{tab:german_k0_nmae}
\small
\begin{tabular}{c|cc|cc|cc}
\toprule
& \multicolumn{2}{c|}{\textbf{Shadow}} & \multicolumn{2}{c|}{\textbf{Few-Shot}} & \multicolumn{2}{c}{\textbf{Zero-Shot}} \\
\textbf{S} & Joint & Cascade & Joint & Cascade & Joint & Cascade \\
\midrule
1 & 0.11 & 0.10 & 0.84 & 0.16 & 0.82 & 0.14 \\
2 & 0.11 & 0.04 & 0.83 & 0.02 & 0.98 & 0.02 \\
3 & 0.10 & 0.02 & 0.13 & 0.02 & 0.29 & 0.02 \\
4 & 0.11 & 0.02 & 0.51 & 0.01 & 0.25 & 0.02 \\
5 & 0.18 & 0.03 & 0.47 & 0.07 & 0.37 & 0.04 \\
6 & 0.11 & 0.03 & 0.25 & 0.02 & 0.40 & 0.04 \\
7 & 0.14 & 0.03 & 0.37 & 0.10 & 0.44 & 0.03 \\
8 & 0.21 & 0.08 & 0.19 & 0.12 & 0.29 & 0.12 \\
9 & 0.23 & 0.09 & 0.21 & 0.09 & 0.21 & 0.16 \\
10 & 0.17 & 0.08 & 0.32 & 0.10 & 0.20 & 0.14 \\
\midrule
\textbf{Mean} & \textbf{0.15} & \textbf{0.05} & \textbf{0.41} & \textbf{0.07} & \textbf{0.43} & \textbf{0.07} \\
\bottomrule
\end{tabular}
\\[2pt]
\footnotesize{NMAE reported (lower is better). Joint struggles at low S in Few-Shot/Zero-Shot without categorical context.}
\end{table}

\begin{table}[!ht]
\centering
\caption{Heart Disease dataset NMAE with K=0 (continuous features only).}
\label{tab:heart_k0_nmae}
\small
\begin{tabular}{c|cc|cc|cc}
\toprule
& \multicolumn{2}{c|}{\textbf{Shadow}} & \multicolumn{2}{c|}{\textbf{Few-Shot}} & \multicolumn{2}{c}{\textbf{Zero-Shot}} \\
\textbf{S} & Joint & Cascade & Joint & Cascade & Joint & Cascade \\
\midrule
8 & 0.18 & 0.10 & 0.23 & 0.03 & 0.18 & 0.03 \\
9 & 0.17 & 0.13 & 0.36 & 0.04 & 0.31 & 0.04 \\
10 & 0.16 & 0.11 & 0.37 & 0.05 & 0.50 & 0.04 \\
11 & 0.15 & 0.10 & 0.36 & 0.04 & 0.46 & 0.04 \\
12 & 0.16 & 0.11 & 0.35 & 0.04 & 0.36 & 0.05 \\
\midrule
\textbf{Mean} & \textbf{0.16} & \textbf{0.11} & \textbf{0.34} & \textbf{0.04} & \textbf{0.36} & \textbf{0.04} \\
\bottomrule
\end{tabular}
\\[2pt]
\footnotesize{NMAE reported (lower is better).}
\end{table}

\begin{table}[!ht]
\centering
\caption{Diabetes Pima dataset NMAE with K=0 (all features are continuous).}
\label{tab:diabetes_k0_nmae}
\small
\begin{tabular}{c|cc|cc|cc}
\toprule
& \multicolumn{2}{c|}{\textbf{Shadow}} & \multicolumn{2}{c|}{\textbf{Few-Shot}} & \multicolumn{2}{c}{\textbf{Zero-Shot}} \\
\textbf{S} & Joint & Cascade & Joint & Cascade & Joint & Cascade \\
\midrule
1 & 0.16 & 0.16 & 0.28 & 0.18 & 0.24 & 0.17 \\
2 & 0.17 & 0.10 & 0.24 & 0.13 & 0.23 & 0.13 \\
3 & 0.15 & 0.08 & 0.17 & 0.06 & 0.20 & 0.07 \\
4 & 0.15 & 0.06 & 0.17 & 0.05 & 0.17 & 0.05 \\
5 & 0.15 & 0.06 & 0.19 & 0.05 & 0.19 & 0.09 \\
6 & 0.12 & 0.06 & 0.22 & 0.05 & 0.24 & 0.05 \\
7 & 0.12 & 0.06 & 0.19 & 0.07 & 0.29 & 0.05 \\
\midrule
\textbf{Mean} & \textbf{0.15} & \textbf{0.08} & \textbf{0.21} & \textbf{0.08} & \textbf{0.22} & \textbf{0.09} \\
\bottomrule
\end{tabular}
\\[2pt]
\footnotesize{NMAE reported (lower is better).}
\end{table}

\textbf{Key observations at K=0:}
\begin{itemize}[leftmargin=*,itemsep=2pt]
    \item \textbf{Cascade dramatically outperforms Joint}: On Adult, Cascade achieves 65\% mean accuracy in Shadow setting while Joint only reaches 22\%. On German Credit, Cascade (74\%) significantly outperforms Joint (44\%).
    \item \textbf{Consistent across all datasets}: Heart Disease shows similar patterns with Cascade achieving 79--89\% vs Joint's 33--55\%.
    \item \textbf{Zero-Shot maintains effectiveness}: Even without real training data, Cascade Probing achieves strong performance (88\% on Heart Disease, 53\% on Adult) using LLM-generated synthetic data.
    \item \textbf{Cascade reduces NMAE significantly}: On Diabetes Pima, Cascade reduces NMAE from 0.15--0.22 to 0.08--0.09 across all settings. For continuous features in mixed datasets, Cascade achieves 3--6$\times$ lower NMAE than Joint on Adult (0.04 vs 0.13--0.15) and German Credit (0.07 vs 0.41--0.43).
    \item \textbf{Joint struggles without categorical context}: On German Credit at S=1--2 (pure continuous features), Joint NMAE exceeds 0.80, indicating near-random predictions. Cascade maintains robust performance (NMAE 0.02--0.16).
\end{itemize}

\subsection{Single-Feature Context (K=1)}
\label{app:k1_results}

With a single known feature ($K=1$), the recipient has minimal side information. This reveals the Privacy Cliff phenomenon: even a single known feature dramatically increases recoverability.

\subsubsection{Accuracy Results at K=1}

The following tables (\Cref{tab:adult_k1,tab:german_k1,tab:heart_k1}) report the mean categorical accuracy.

\begin{table}[!ht]
\centering
\caption{Adult dataset results with K=1 (single known feature).}
\label{tab:adult_k1}
\small
\begin{tabular}{c|cc|cc|cc}
\toprule
& \multicolumn{2}{c|}{\textbf{Shadow}} & \multicolumn{2}{c|}{\textbf{Few-Shot}} & \multicolumn{2}{c}{\textbf{Zero-Shot}} \\
\textbf{S} & Joint & Cascade & Joint & Cascade & Joint & Cascade \\
\midrule
1 & 0.99 & 0.96 & 0.94 & 0.91 & 0.81 & 0.78 \\
2 & 0.98 & 0.98 & 0.93 & 0.92 & 0.84 & 0.78 \\
3 & 0.96 & 0.95 & 0.89 & 0.89 & 0.81 & 0.79 \\
4 & 0.96 & 0.96 & 0.92 & 0.89 & 0.84 & 0.85 \\
5 & 0.96 & 0.96 & 0.90 & 0.90 & 0.83 & 0.83 \\
6 & 0.96 & 0.95 & 0.90 & 0.91 & 0.84 & 0.86 \\
7 & 0.96 & 0.95 & 0.91 & 0.90 & 0.84 & 0.83 \\
\midrule
\textbf{Mean} & \textbf{0.97} & \textbf{0.96} & \textbf{0.91} & \textbf{0.90} & \textbf{0.83} & \textbf{0.82} \\
\bottomrule
\end{tabular}
\\[2pt]
\footnotesize{Mean categorical accuracy reported (higher is better).}
\end{table}

\begin{table}[!ht]
\centering
\caption{German Credit dataset results with K=1 (single known feature).}
\label{tab:german_k1}
\small
\begin{tabular}{c|cc|cc|cc}
\toprule
& \multicolumn{2}{c|}{\textbf{Shadow}} & \multicolumn{2}{c|}{\textbf{Few-Shot}} & \multicolumn{2}{c}{\textbf{Zero-Shot}} \\
\textbf{S} & Joint & Cascade & Joint & Cascade & Joint & Cascade \\
\midrule
2 & 1.00 & 0.96 & 1.00 & 1.00 & 0.99 & 1.00 \\
3 & 0.84 & 0.78 & 0.86 & 0.83 & 0.72 & 0.67 \\
4 & 0.84 & 0.77 & 0.84 & 0.86 & 0.67 & 0.62 \\
5 & 0.85 & 0.79 & 0.83 & 0.83 & 0.71 & 0.64 \\
6 & 0.81 & 0.80 & 0.83 & 0.86 & 0.72 & 0.72 \\
7 & 0.81 & 0.79 & 0.85 & 0.84 & 0.71 & 0.68 \\
\midrule
\textbf{Mean} & \textbf{0.86} & \textbf{0.81} & \textbf{0.87} & \textbf{0.87} & \textbf{0.75} & \textbf{0.72} \\
\bottomrule
\end{tabular}
\\[2pt]
\footnotesize{Mean categorical accuracy reported (higher is better).}
\end{table}

\begin{table}[!ht]
\centering
\caption{Heart Disease dataset results with K=1 (single known feature).}
\label{tab:heart_k1}
\small
\begin{tabular}{c|cc|cc|cc}
\toprule
& \multicolumn{2}{c|}{\textbf{Shadow}} & \multicolumn{2}{c|}{\textbf{Few-Shot}} & \multicolumn{2}{c}{\textbf{Zero-Shot}} \\
\textbf{S} & Joint & Cascade & Joint & Cascade & Joint & Cascade \\
\midrule
1 & 0.90 & 0.90 & 0.97 & 1.00 & 0.97 & 0.97 \\
2 & 0.85 & 0.83 & 0.90 & 0.97 & 0.80 & 0.88 \\
3 & 0.91 & 0.83 & 0.87 & 0.92 & 0.87 & 0.88 \\
4 & 0.88 & 0.85 & 0.73 & 0.81 & 0.72 & 0.79 \\
5 & 0.85 & 0.81 & 0.78 & 0.82 & 0.73 & 0.82 \\
6 & 0.87 & 0.87 & 0.84 & 0.86 & 0.82 & 0.86 \\
7 & 0.81 & 0.79 & 0.79 & 0.84 & 0.72 & 0.84 \\
8 & 0.83 & 0.78 & 0.68 & 0.83 & 0.78 & 0.84 \\
9 & 0.84 & 0.76 & 0.80 & 0.85 & 0.79 & 0.87 \\
10 & 0.82 & 0.80 & 0.80 & 0.83 & 0.73 & 0.86 \\
11 & 0.80 & 0.80 & 0.80 & 0.83 & 0.77 & 0.83 \\
12 & 0.82 & 0.78 & 0.79 & 0.84 & 0.68 & 0.84 \\
\midrule
\textbf{Mean} & \textbf{0.85} & \textbf{0.82} & \textbf{0.81} & \textbf{0.87} & \textbf{0.78} & \textbf{0.86} \\
\bottomrule
\end{tabular}
\\[2pt]
\footnotesize{Mean categorical accuracy reported (higher is better).}
\end{table}

\subsubsection{Continuous Feature Results (NMAE) at K=1}

The following tables (\Cref{tab:adult_k1_nmae,tab:german_k1_nmae,tab:heart_k1_nmae,tab:diabetes_k1_nmae}) report NMAE for continuous features in datasets with mixed feature types at K=1.

\begin{table}[!ht]
\centering
\caption{Adult dataset NMAE with K=1 (continuous features only).}
\label{tab:adult_k1_nmae}
\small
\begin{tabular}{c|cc|cc|cc}
\toprule
& \multicolumn{2}{c|}{\textbf{Shadow}} & \multicolumn{2}{c|}{\textbf{Few-Shot}} & \multicolumn{2}{c}{\textbf{Zero-Shot}} \\
\textbf{S} & Joint & Cascade & Joint & Cascade & Joint & Cascade \\
\midrule
2 & 0.02 & 0.01 & 0.03 & 0.02 & 0.03 & 0.03 \\
3 & 0.02 & 0.01 & 0.03 & 0.02 & 0.04 & 0.03 \\
4 & 0.02 & 0.01 & 0.03 & 0.02 & 0.04 & 0.03 \\
5 & 0.03 & 0.01 & 0.03 & 0.02 & 0.04 & 0.03 \\
6 & 0.01 & 0.01 & 0.02 & 0.01 & 0.03 & 0.01 \\
7 & 0.01 & 0.00 & 0.02 & 0.01 & 0.02 & 0.01 \\
\midrule
\textbf{Mean} & \textbf{0.02} & \textbf{0.01} & \textbf{0.03} & \textbf{0.02} & \textbf{0.03} & \textbf{0.02} \\
\bottomrule
\end{tabular}
\\[2pt]
\footnotesize{NMAE reported (lower is better). S=1 omitted (no continuous sensitive features).}
\end{table}

\begin{table}[!ht]
\centering
\caption{German Credit dataset NMAE with K=1 (continuous features only).}
\label{tab:german_k1_nmae}
\small
\begin{tabular}{c|cc|cc|cc}
\toprule
& \multicolumn{2}{c|}{\textbf{Shadow}} & \multicolumn{2}{c|}{\textbf{Few-Shot}} & \multicolumn{2}{c}{\textbf{Zero-Shot}} \\
\textbf{S} & Joint & Cascade & Joint & Cascade & Joint & Cascade \\
\midrule
1 & 0.02 & 0.02 & 0.01 & 0.02 & 0.02 & 0.03 \\
2 & 0.02 & 0.02 & 0.01 & 0.01 & 0.02 & 0.02 \\
3 & 0.03 & 0.02 & 0.03 & 0.01 & 0.03 & 0.02 \\
4 & 0.04 & 0.02 & 0.02 & 0.01 & 0.03 & 0.02 \\
5 & 0.04 & 0.04 & 0.03 & 0.03 & 0.05 & 0.04 \\
6 & 0.05 & 0.03 & 0.04 & 0.03 & 0.06 & 0.03 \\
7 & 0.04 & 0.03 & 0.03 & 0.02 & 0.05 & 0.03 \\
\midrule
\textbf{Mean} & \textbf{0.03} & \textbf{0.03} & \textbf{0.03} & \textbf{0.02} & \textbf{0.04} & \textbf{0.03} \\
\bottomrule
\end{tabular}
\\[2pt]
\footnotesize{NMAE reported (lower is better).}
\end{table}

\begin{table}[!ht]
\centering
\caption{Heart Disease dataset NMAE with K=1 (continuous features only).}
\label{tab:heart_k1_nmae}
\small
\begin{tabular}{c|cc|cc|cc}
\toprule
& \multicolumn{2}{c|}{\textbf{Shadow}} & \multicolumn{2}{c|}{\textbf{Few-Shot}} & \multicolumn{2}{c}{\textbf{Zero-Shot}} \\
\textbf{S} & Joint & Cascade & Joint & Cascade & Joint & Cascade \\
\midrule
8 & 0.09 & 0.12 & 0.12 & 0.05 & 0.13 & 0.05 \\
9 & 0.13 & 0.13 & 0.16 & 0.07 & 0.16 & 0.07 \\
10 & 0.12 & 0.11 & 0.13 & 0.07 & 0.18 & 0.07 \\
11 & 0.12 & 0.11 & 0.11 & 0.07 & 0.12 & 0.08 \\
12 & 0.12 & 0.11 & 0.13 & 0.07 & 0.13 & 0.08 \\
\midrule
\textbf{Mean} & \textbf{0.12} & \textbf{0.12} & \textbf{0.13} & \textbf{0.07} & \textbf{0.14} & \textbf{0.07} \\
\bottomrule
\end{tabular}
\\[2pt]
\footnotesize{NMAE reported (lower is better). S=1--7 omit continuous features in sensitive set.}
\end{table}

\begin{table}[!ht]
\centering
\caption{Diabetes Pima dataset NMAE with K=1 (all features are continuous).}
\label{tab:diabetes_k1_nmae}
\small
\begin{tabular}{c|cc|cc|cc}
\toprule
& \multicolumn{2}{c|}{\textbf{Shadow}} & \multicolumn{2}{c|}{\textbf{Few-Shot}} & \multicolumn{2}{c}{\textbf{Zero-Shot}} \\
\textbf{S} & Joint & Cascade & Joint & Cascade & Joint & Cascade \\
\midrule
1 & 0.07 & 0.09 & 0.09 & 0.10 & 0.08 & 0.09 \\
2 & 0.05 & 0.07 & 0.07 & 0.07 & 0.07 & 0.08 \\
3 & 0.06 & 0.06 & 0.07 & 0.07 & 0.07 & 0.08 \\
4 & 0.05 & 0.06 & 0.06 & 0.07 & 0.07 & 0.07 \\
5 & 0.05 & 0.05 & 0.06 & 0.06 & 0.06 & 0.06 \\
6 & 0.05 & 0.06 & 0.07 & 0.07 & 0.08 & 0.07 \\
7 & 0.05 & 0.05 & 0.06 & 0.06 & 0.08 & 0.06 \\
\midrule
\textbf{Mean} & \textbf{0.05} & \textbf{0.06} & \textbf{0.07} & \textbf{0.07} & \textbf{0.07} & \textbf{0.07} \\
\bottomrule
\end{tabular}
\\[2pt]
\footnotesize{NMAE reported (lower is better).}
\end{table}

\textbf{Key observations at K=1:}
\begin{itemize}[leftmargin=*,itemsep=2pt]
    \item \textbf{Dramatic improvement from K=0}: Joint Probing jumps from 19--55\% to 75--97\% accuracy with just one known feature, confirming the Privacy Cliff.
    \item \textbf{Both methods perform well}: With context, the gap between Joint and Cascade narrows---both achieve high accuracy.
    \item \textbf{Cascade maintains advantage in low-resource settings}: On Heart Disease Zero-Shot, Cascade (86\%) outperforms Joint (78\%) by 8 percentage points.
\end{itemize}

\subsection[Per-Attribute Recovery]{\CR{Per-Attribute Recovery}}
\label{app:per_attribute_recovery}

\CR{\Cref{tab:per_attribute_recovery,tab:diabetes_per_attribute_recovery} report per-attribute recovery in the Shadow setting at $K{=}0$ and $K{=}1$ across Adult, German Credit, Heart Disease, and Diabetes Pima. The Heart and Diabetes results use $S{=}6$ and are averaged over three seeds. Their revealed attributes at $K{=}1$ are sex and glucose, respectively.}

\begin{table}[!ht]
\centering
\caption{\CR{Per-attribute categorical recovery for Cascade Probing in the Shadow setting. Acc. is accuracy, Bal. is balanced accuracy, and F1 is macro-F1 (all higher is better). Classes gives the number of categories. Majority is the majority-class rate, providing an accuracy baseline.}}
\label{tab:per_attribute_recovery}
\begingroup
\color{crcolor}
\small
\setlength{\tabcolsep}{3pt}
\renewcommand{\arraystretch}{1.1}
\begin{tabular*}{\textwidth}{@{\extracolsep{\fill}}lccrrrrrr@{}}
\toprule
& & & \multicolumn{3}{c}{$K=0$} & \multicolumn{3}{c}{$K=1$} \\
\cmidrule(lr){4-6}\cmidrule(l){7-9}
\textbf{Attribute} & \textbf{Classes} & \textbf{Majority} & \textbf{Acc.} & \textbf{Bal.} & \textbf{F1} & \textbf{Acc.} & \textbf{Bal.} & \textbf{F1} \\
\midrule
Adult occupation & 15 & 0.18 & 0.50 & 0.43 & 0.41 & 0.93 & 0.86 & 0.86 \\
Adult education & 16 & 0.34 & 0.77 & 0.65 & 0.57 & 0.92 & 0.83 & 0.76 \\
Adult marital status & 7 & 0.45 & 0.62 & 0.38 & 0.33 & 0.96 & 0.85 & 0.85 \\
Adult relationship & 6 & 0.40 & 0.68 & 0.61 & 0.54 & 0.94 & 0.84 & 0.85 \\
\midrule
German checking account & 4 & 0.38 & 0.98 & 0.98 & 0.97 & 0.98 & 0.98 & 0.98 \\
German savings account & 5 & 0.61 & 0.61 & 0.20 & 0.15 & 0.78 & 0.59 & 0.59 \\
German credit history & 5 & 0.55 & 0.80 & 0.60 & 0.61 & 0.82 & 0.64 & 0.64 \\
German purpose & 11 & 0.25 & 0.65 & 0.39 & 0.38 & 0.85 & 0.57 & 0.56 \\
\midrule
Heart fasting blood sugar & 2 & 0.80 & 0.80 & 0.50 & 0.44 & 0.80 & 0.53 & 0.49 \\
Heart thal & 3 & 0.60 & 0.82 & 0.64 & 0.61 & 0.81 & 0.71 & 0.67 \\
Heart chest pain type & 4 & 0.52 & 0.87 & 0.77 & 0.76 & 0.84 & 0.72 & 0.71 \\
Heart number of vessels & 4 & 0.46 & 0.74 & 0.64 & 0.63 & 0.69 & 0.58 & 0.54 \\
Heart exercise angina & 2 & 0.63 & 0.78 & 0.74 & 0.75 & 0.88 & 0.85 & 0.86 \\
Heart slope & 3 & 0.54 & 0.81 & 0.66 & 0.61 & 0.81 & 0.60 & 0.60 \\
\bottomrule
\end{tabular*}
\endgroup
\end{table}

\begin{table}[!ht]
\centering
\caption{\CR{Per-attribute NMAE ($\downarrow$) for Cascade Probing on Diabetes Pima in the Shadow setting, with $S{=}6$ and three seeds. Glucose becomes public at $K{=}1$ and diabetes pedigree enters the sensitive set.}}
\label{tab:diabetes_per_attribute_recovery}
\begingroup
\color{crcolor}
\small
\setlength{\tabcolsep}{12pt}
\renewcommand{\arraystretch}{1.1}
\begin{tabular}{@{}lrr@{}}
\toprule
\textbf{Attribute} & $K=0$ & $K=1$ \\
\midrule
Insulin & 0.056 & 0.044 \\
Glucose & 0.023 & \text{Public} \\
Age & 0.040 & 0.031 \\
Skin thickness & 0.044 & 0.038 \\
Blood pressure & 0.051 & 0.038 \\
Pregnancies & 0.066 & 0.055 \\
Diabetes pedigree & \text{Not targeted} & 0.064 \\
\bottomrule
\end{tabular}
\endgroup
\end{table}

\section{Target Normalization Ablation: Full Results}
\label{app:target_norm_ablation}

This section provides complete results for the target normalization ablation study across all four datasets (\Cref{tab:target_norm_ablation_full}), complementing the German Credit results in \Cref{tab:target_norm_ablation}.

\begin{table}[t]
\centering
\caption{Effect of target normalization on attribute inference across all datasets ($K{=}3$, $S{=}3$).}
\label{tab:target_norm_ablation_full}
\small
\begin{tabular}{llcccc}
\toprule
\multirow{2}{*}{\textbf{Dataset}} & \multirow{2}{*}{\textbf{Method}} & \multicolumn{2}{c}{\textbf{Accuracy $\uparrow$}} & \multicolumn{2}{c}{\textbf{NMAE $\downarrow$}} \\
\cmidrule(lr){3-4} \cmidrule(lr){5-6}
& & With & Without & With & Without \\
\midrule
\multirow{2}{*}{Adult}
  & Joint   & 0.883 & 0.185 & 0.033 & 0.016 \\
  & Cascade & 0.888 & 0.628 & 0.021 & 0.017 \\
\midrule
\multirow{2}{*}{German Credit}
  & Joint   & 0.940 & 0.230 & 0.043 & 0.140 \\
  & Cascade & 0.935 & 0.930 & 0.039 & 0.151 \\
\midrule
\multirow{2}{*}{Heart Disease$^\dagger$}
  & Joint   & --- & --- & 0.038 & 0.117 \\
  & Cascade & --- & --- & 0.050 & 0.070 \\
\midrule
\multirow{2}{*}{Diabetes$^\dagger$}
  & Joint   & --- & --- & 0.042 & 0.104 \\
  & Cascade & --- & --- & 0.045 & 0.037 \\
\bottomrule
\end{tabular}

\vspace{1mm}
\footnotesize{$^\dagger$Only continuous sensitive features at $S{=}3$.}
\end{table}

These findings have important implications for practitioners:

\begin{itemize}[leftmargin=*,itemsep=2pt]
    \item \textbf{Joint Probing requires careful preprocessing}: Target normalization is essential for balanced multi-task learning across heterogeneous feature types.
    \item \textbf{Cascade Probing avoids this trap}: independent per-feature heads prevent loss-domination, removing the need for normalization.
\end{itemize}

\section{Additional Analyses}
\label{app:additional}

\subsection{Recovery Order Ablation}
\label{app:recovery_order}

We compare four recovery orderings (Shadow, $K{=}0$, $S{=}4$):
(1)~\textbf{Greedy} (ours): select features by validation performance,
(2)~\textbf{Random}: average over 5 random permutations ($\pm$ std),
(3)~\textbf{Reverse}: hard-to-easy,
(4)~\textbf{Exhaustive}: best of all $S!$ permutations (oracle upper bound).

\begin{table}[!ht]
\centering
\caption{Recovery order ablation at $K{=}0$, $S{=}4$ (Shadow, Cascade).}
\label{tab:recovery_order}
\small
\begin{tabular}{l|cccc}
\toprule
\textbf{Dataset} & \textbf{Greedy} & \textbf{Random} & \textbf{Reverse} & \textbf{Exhaustive} \\
\midrule
Heart (Acc $\uparrow$) & \textbf{0.880} & 0.791 \scriptsize{$\pm$.032} & 0.746 & 0.896 \\
Diabetes (NMAE $\downarrow$) & \textbf{0.060} & 0.066 \scriptsize{$\pm$.003} & 0.071 & 0.048 \\
\bottomrule
\end{tabular}
\end{table}

The greedy heuristic is the best non-oracle strategy, achieving performance within 1--2\% of the exhaustive oracle. Reverse (hard-to-easy) performs worst.

\subsection{Decoder Architecture Ablation}
\label{app:decoder_arch}

We test 7 decoder architectures spanning a 292$\times$ parameter range to assess sensitivity to decoder capacity (Few-Shot, Cascade, $K{=}0$, averaged over $S$).

\begin{table}[!ht]
\centering
\caption{Decoder architecture ablation ($K{=}0$, Few-Shot, Cascade).}
\label{tab:decoder_arch}
\small
\begin{tabular}{lr|cccc}
\toprule
\textbf{Architecture} & \textbf{Params} & \textbf{Adult} & \textbf{German} & \textbf{Heart} & \textbf{Diabetes} \\
& & Acc $\uparrow$ & Acc $\uparrow$ & Acc $\uparrow$ & NMAE $\downarrow$ \\
\midrule
Linear & 49K & .500 & .630 & .760 & .067 \\
MLP 2L & 58K & .560 & .610 & .870 & .074 \\
MLP 3L (default) & 363K & .550 & .590 & .890 & .080 \\
MLP 4L & 1.1M & .520 & .590 & .880 & .069 \\
Transformer 4L & 3.3M & .540 & .600 & .780 & .063 \\
Transformer 6L & 4.8M & .420 & .510 & .740 & .057 \\
Transformer 8L & 14.3M & .370 & .360 & .690 & .114 \\
\bottomrule
\end{tabular}
\end{table}

Recoverability is stable across small-to-medium decoders (49K--3.3M parameters). Even a 49K linear decoder achieves comparable accuracy to the 363K default MLP. Very large decoders (4.8M+) underperform, consistent with overfitting in the high-capacity regime. This confirms the leakage is an intrinsic property of the embeddings.

\subsection{Per-Feature Privacy Cliff Analysis}
\label{app:per_feature_cliff}

To test whether specific anchor features drive the Privacy Cliff, we use each feature as the sole known feature ($K{=}1$), probe all remaining features ($S{=}N{-}1$), and rank features by the recoverability they enable (Shadow, Joint).

\begin{table}[!ht]
\centering
\caption{Best vs.\ worst anchor feature across datasets.}
\label{tab:danger_summary}
\small
\begin{tabular}{lcccc}
\toprule
\textbf{Dataset} & \textbf{Best Anchor} & \textbf{Score} & \textbf{Worst Anchor} & \textbf{Gap} \\
\midrule
Adult (Acc) & workclass & 0.960 & education & 0.036 \\
German (Acc) & property & 0.800 & foreign\_worker & 0.061 \\
Heart (Acc) & resting\_ecg & 0.852 & resting\_bp & 0.077 \\
Diabetes (NMAE) & glucose & 0.010 & pregnancies & 0.033 \\
\bottomrule
\end{tabular}
\end{table}

Even the worst anchor yields high recoverability (lowest categorical accuracy is 0.739 on German Credit), meaning revealing \emph{any} single feature is far more dangerous than revealing none. The gap between best and worst anchor reaches 7.7pp on Heart Disease.

\subsection{Iterative Refinement Baseline}
\label{app:iterative_refinement}

We implement an iterative refinement (IR) baseline that predicts all features jointly, then refines over $T$ rounds by feeding predictions back as context (Shadow, $K{=}0$).

\begin{table}[!ht]
\centering
\caption{Iterative Refinement vs.\ Joint and Cascade Probing ($K{=}0$, Shadow).}
\label{tab:iterative_refinement}
\small
\begin{tabular}{l|c|cc|c}
\toprule
\textbf{Dataset} & \textbf{Joint} & \textbf{IR ($T{=}3$)} & \textbf{IR ($T{=}5$)} & \textbf{Cascade} \\
\midrule
Heart Disease (Acc $\uparrow$) & 0.550 & 0.610 & 0.620 & \textbf{0.790} \\
Diabetes Pima (NMAE $\downarrow$) & 0.150 & 0.120 & 0.110 & \textbf{0.080} \\
\bottomrule
\end{tabular}
\end{table}

IR improves over Joint, confirming that iterative correction helps. Cascade still outperforms IR by a large margin, showing that sequential dependency modeling is more effective than simultaneous prediction with refinement.

\subsection{L2 Normalization Robustness}
\label{app:l2norm}

We test whether L2 normalization of embeddings reduces recoverability (Few-Shot, Cascade Probing, $K{=}0$, averaged over $S$).

\begin{table}[!ht]
\centering
\caption{Effect of L2 normalization on probing performance.}
\label{tab:l2norm}
\small
\begin{tabular}{l|cc}
\toprule
\textbf{Dataset} & \textbf{Baseline} & \textbf{L2-Norm} \\
\midrule
Adult (Acc) & .550 & .540 \\
German (Acc) & .590 & .590 \\
Heart (Acc) & .890 & .910 \\
Diabetes (NMAE) & .080 & .080 \\
\bottomrule
\end{tabular}
\end{table}

L2 normalization does not reduce recoverability; performance is unchanged across all datasets.

\subsection{LLM Data Efficiency}
\label{app:llm_ablation}

We study the efficiency of LLM-based shadow data generation by varying (i)~the synthetic training budget $N_{\text{syn}}$ and (ii)~the few-shot prompting budget $N_{\text{shot}}$ ($K{=}0$, Cascade, continuous features).

\begin{figure}[!ht]
    \centering
    \includegraphics[width=0.7\textwidth]{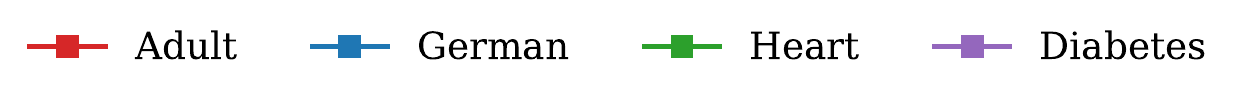}
    \vspace{-0.3cm}
    \begin{subfigure}[b]{0.45\textwidth}
        \centering
        \includegraphics[width=\textwidth]{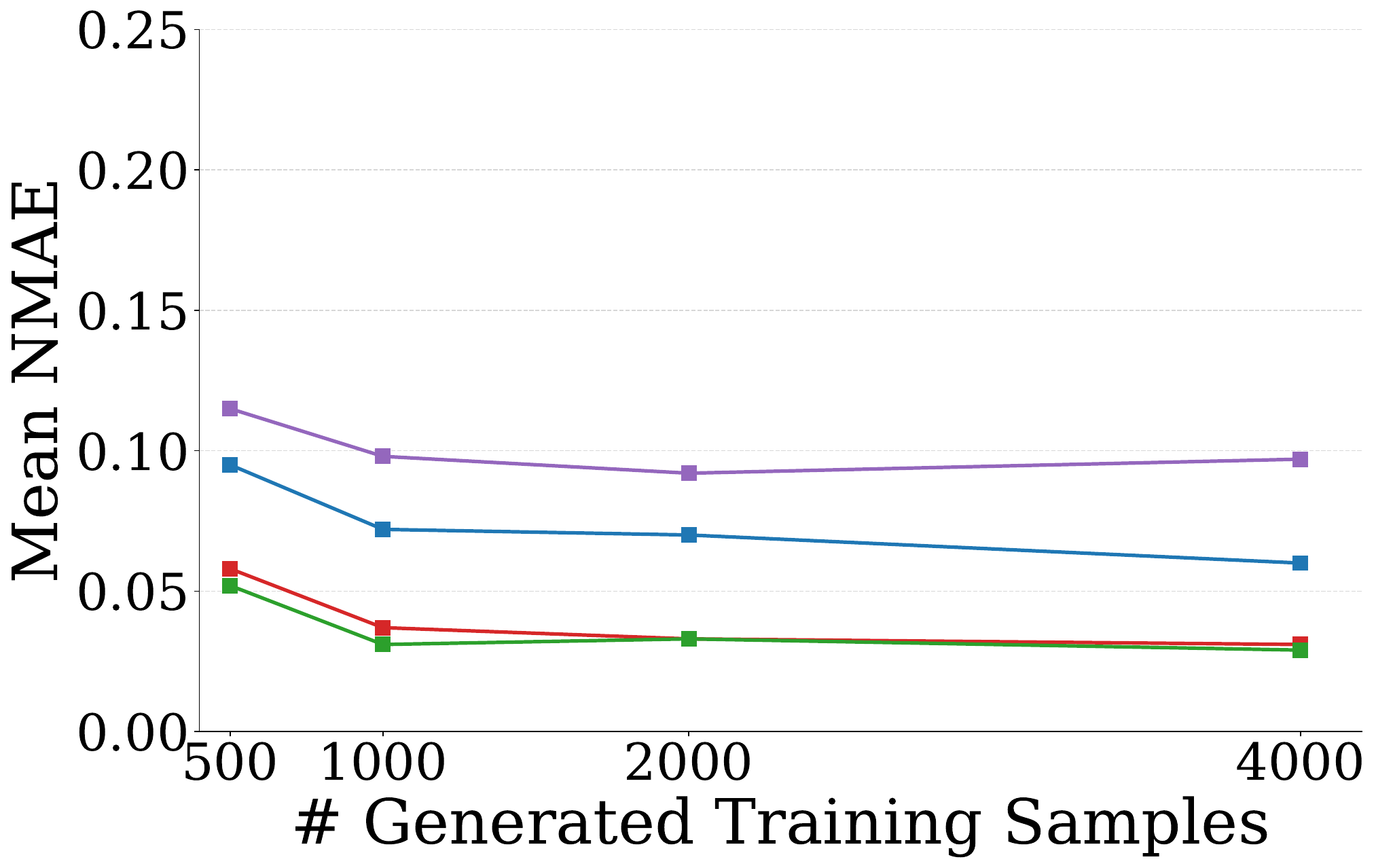}
        \caption{Varying $N_{\text{syn}}$.}
        \label{fig:ablation_training_app}
    \end{subfigure}
    \hfill
    \begin{subfigure}[b]{0.45\textwidth}
        \centering
        \includegraphics[width=\textwidth]{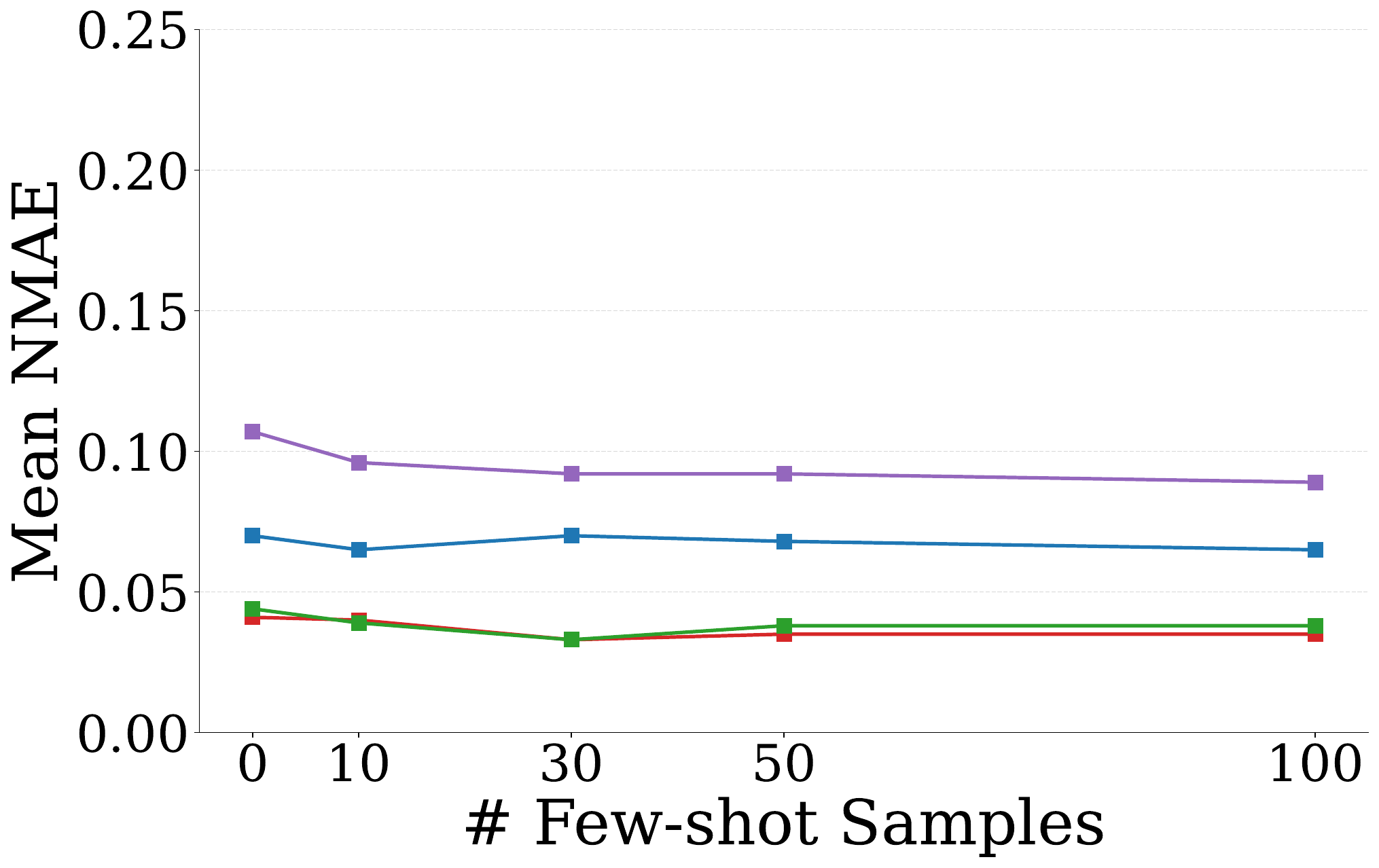}
        \caption{Varying $N_{\text{shot}}$.}
        \label{fig:ablation_fewshot_app}
    \end{subfigure}
    \caption{LLM data efficiency ($K{=}0$, Cascade, mean NMAE on continuous features).}
    \label{fig:llm_ablation_app}
\end{figure}

Increasing $N_{\text{syn}}$ improves inversion with diminishing returns, flattening around 1000 samples. For the few-shot ablation ($N_{\text{syn}}{=}2000$), most improvement comes from the first few real exemplars.

\subsection{Target Normalization Ablation}
\label{app:target_norm}

\begin{table}[t]
\centering
\caption{Effect of target normalization on German Credit ($K{=}3$, $S{=}3$).}
\label{tab:target_norm_ablation}
\small
\begin{tabular}{lcccc}
\toprule
\multirow{2}{*}{\textbf{Method}} & \multicolumn{2}{c}{\textbf{Accuracy $\uparrow$}} & \multicolumn{2}{c}{\textbf{NMAE $\downarrow$}} \\
\cmidrule(lr){2-3} \cmidrule(lr){4-5}
& With & Without & With & Without \\
\midrule
Joint   & 0.940 & 0.230 & 0.043 & 0.140 \\
Cascade & 0.935 & 0.930 & 0.039 & 0.151 \\
\bottomrule
\end{tabular}
\vspace{-0.5cm}
\end{table}

Target normalization is essential for Joint Probing. \Cref{tab:target_norm_ablation} shows that omitting normalization on German Credit collapses Joint categorical accuracy from 94.0\% to 23.0\%, while Cascade maintains robust accuracy ($\sim$93\%) even without normalization. Full results across all datasets are in \Cref{app:target_norm_ablation}.

\subsection[Recovery on High-Dimensional Datasets]{\CR{Recovery on High-Dimensional Datasets}}
\label{app:wider_recovery}

\CR{We evaluate recovery of $S{=}50$ sensitive attributes on COIL2000 and Communities \& Crime at $K{=}0$ in the Shadow setting. These experiments extend the evaluation to tables with 85 categorical and 100 continuous features, respectively. Unlike \Cref{tab:k0_comparison}, which averages over sensitive-set sizes, \Cref{tab:wider_recovery} reports a fixed $S{=}50$.}

\begin{table}[!ht]
\centering
\caption{\CR{Recovery on high-dimensional datasets with $S{=}50$ sensitive targets at $K{=}0$ in the Shadow setting. COIL2000 reports categorical accuracy ($\uparrow$) and Communities \& Crime (C\&C) reports NMAE ($\downarrow$), averaged over the sensitive attributes. Best per row in bold.}}
\label{tab:wider_recovery}
\small
\setlength{\tabcolsep}{4pt}
\renewcommand{\arraystretch}{1.12}
\color{crcolor}
\begin{tabular*}{\textwidth}{@{\extracolsep{\fill}}lcccccc@{}}
\toprule
\textbf{Dataset (metric)} & \textbf{Joint} & \textbf{DirectOpt} & \textbf{WGAN} & \textbf{TabSyn} & \textbf{UIFV} & \textbf{Cascade} \\
\midrule
COIL2000 (Acc.) & 0.674 & 0.346 & 0.411 & 0.443 & 0.430 & \textbf{0.699} \\
C\&C (NMAE) & 0.064 & 0.145 & 0.108 & 0.099 & 0.094 & \textbf{0.060} \\
\bottomrule
\end{tabular*}
\end{table}

\CR{Cascade achieves the strongest recovery on both datasets. Joint Probing is the closest baseline, with 0.674 accuracy on COIL2000 and 0.064 NMAE on Communities \& Crime. The smaller gaps show that Cascade's advantage varies across datasets, while substantial recoverability persists with 50 sensitive targets. The cost of discovery and inference for these high-dimensional datasets is reported in \Cref{tab:wider_overhead}.}

\subsection{Computational Overhead}
\label{app:computational_overhead}

\CR{Strategy Discovery is performed once for a fixed audit configuration. For $S$ sensitive targets, it trains $S+(S-1)+\cdots+1=S(S+1)/2$ candidate probes. The selected probes and recovery order are retained and reused across records without retraining. We report wall-clock times on an NVIDIA A100.} \CR{\Cref{tab:overhead} reports the original German Credit experiment with 20 features and 2K training samples.}

\begin{table}[!ht]
\centering
\caption{Computational overhead of Strategy Discovery and per-record inference.}
\label{tab:overhead}
\small
\begin{tabular}{c|cc}
\toprule
$S$ & \textbf{Discovery time} & \textbf{Per-record inference} \\
\midrule
1 & 5.5s & 0.8ms \\
4 & 34.7s & 1.8ms \\
10 & 3.7 min & 3.9ms \\
20 (all) & 12.0 min & 7.2ms \\
\bottomrule
\end{tabular}
\end{table}

\CR{\Cref{tab:wider_overhead} extends the timing evaluation to COIL2000 and Communities \& Crime at $K{=}0$ in the Shadow setting. Discovery cost increases substantially with the number of sensitive targets, reaching 105.6 minutes on COIL2000 at $S{=}50$. This offline cost is amortized across records under the same audit configuration. Per-record inference grows approximately linearly over the measured settings and takes 13.1 ms on Communities \& Crime and 36.9 ms on COIL2000 at $S{=}50$.}

\begin{table}[!ht]
\centering
\caption{\CR{Strategy Discovery and per-record inference times on high-dimensional datasets at $K{=}0$ in the Shadow setting, measured on an NVIDIA A100. Discovery is an offline cost for a fixed audit configuration.}}
\label{tab:wider_overhead}
\small
\setlength{\tabcolsep}{6pt}
\renewcommand{\arraystretch}{1.12}
\color{crcolor}
\begin{tabular*}{\textwidth}{@{\extracolsep{\fill}}ccccc@{}}
\toprule
& \multicolumn{2}{c}{\textbf{Communities \& Crime}} & \multicolumn{2}{c}{\textbf{COIL2000}} \\
\cmidrule(lr){2-3}\cmidrule(l){4-5}
$S$ & Discovery (min) & Inference (ms/record) & Discovery (min) & Inference (ms/record) \\
\midrule
10 & 1.0 & 2.6 & 4.5 & 7.6 \\
30 & 6.0 & 7.8 & 37.7 & 22.7 \\
50 & 17.1 & 13.1 & 105.6 & 36.9 \\
\bottomrule
\end{tabular*}
\end{table}

\end{document}